\documentclass[
reprint,
nofootinbib,
amsmath,amssymb,
aps,
prx,
twocolumn,
floatfix,
]{revtex4-2}

\usepackage{float}      
\usepackage{amsmath}
\usepackage{MnSymbol}   
\usepackage{dcolumn}    
\usepackage{braket}
\usepackage{subcaption}
\usepackage{graphicx}
\usepackage[dvipsnames]{xcolor}

\usepackage{hyperref}
\definecolor{bblue}{RGB}{0, 126, 204}
\definecolor{dgreen}{RGB}{0,102,51}
\definecolor{blueus}{RGB}{10, 49, 97}
\definecolor{teal}{RGB}{0,128,128}
\definecolor{orangered}{RGB}{255,69,0}
\hypersetup{
	unicode=false,          
	pdftoolbar=true,        
	pdfmenubar=true,        
	pdffitwindow=false,     
	pdfstartview={FitH},    
	pdftitle={Gibbs-State Preparation with Flying Rydberg Atoms},
    pdfauthor={Simeon Bentke, Mauro D'Arcangelo, Vittorio Vitale},
    pdfkeywords={Gibbs state, Rydberg atoms, repeated interactions, detailed balance},
	pdfsubject={},   
	pdfcreator={},   
	pdfproducer={}, 
	pdfnewwindow=true,      
    colorlinks=true,
    allcolors=blueus
}

\newcommand{\abs}[1]{\lvert #1 \rvert}

\graphicspath{{./figs/}}

\DeclareMathOperator{\Tr}{Tr}

\begin{document}

\title{Gibbs-State Preparation with Flying Rydberg Atoms} 

\author{Simeon Bentke}
\email{simeon.bentke@pasqal.com}
\author{Mauro D'Arcangelo}
\email{mauro.darcangelo@pasqal.com}
\author{Vittorio Vitale}
\email{vittorio.vitale@pasqal.com}
\affiliation{Pasqal, 24 rue Emile Baudot, 91120 Palaiseau, France}%

\date{\today}

\begin{abstract}
Preparing quantum thermal states is a central task in quantum simulation, enabling the study of equilibrium properties. Dissipative preparation protocols based on repeated interactions with bath qubits require shaped couplings that are challenging to realize on analog hardware. We propose an implementation in Rydberg-atom arrays in which bath atoms fly along straight trajectories past stationary system atoms. The trajectories determine how the system exchanges energy with the bath through the distance-dependent van der Waals interaction, allowing the thermalization dynamics to be engineered through atomic motion. We derive the spectrum of the flyby coupling in closed form and optimize the trajectory parameters to approximate detailed balance at a prescribed temperature. For trajectories passing multiple system sites, we derive a phase-matching condition that preserves detailed-balance accuracy and enables faster convergence. Numerical simulations of transverse-field Ising models in one and two dimensions demonstrate preparation of states close to the target Gibbs state. In one-dimensional chains, phase-matched parallel flybys require an approximately size-independent number of preparation rounds over the sizes studied.
\end{abstract}

\maketitle

\section{Introduction}
\label{sec:introduction}

Thermal-state preparation is a central task in quantum simulation~\cite{dalzell2025quantum}.
For a system with Hamiltonian $H_S$, equilibrium at inverse
temperature $\beta$ is described by the Gibbs state
\begin{equation}
    \rho_\beta = \frac{e^{-\beta H_S}}{\mathcal{Z}_\beta},
    \qquad
    \mathcal{Z}_\beta = \Tr\!\left(e^{-\beta H_S}\right).
    \label{eq:gibbs}
\end{equation}
Throughout, we use units in which $\hbar = k_B = 1$. Gibbs states describe the thermal equilibrium of a quantum
system and provide access to its finite-temperature
properties~\cite{Alhambra2023}.
At sufficiently low temperatures, the Gibbs state
concentrates on the ground-state subspace. This makes
thermal-state preparation relevant to ground-state
problems in quantum many-body physics~\cite{lemieux2021resource}
and quantum chemistry~\cite{cao2019quantum}.
Gibbs sampling also serves as a subroutine in quantum algorithms for
semidefinite programming~\cite{brandao2017quantum} and can exhibit a
quantum computational advantage for certain families of local
Hamiltonians even at constant
temperature~\cite{bergamaschi2024quantum,rajakumar2026gibbs}. For many interacting quantum systems, estimating thermal expectation
values or sampling measurement outcomes from the Gibbs state remains
challenging on a classical computer~\cite{Alhambra2023}. In quantum Monte Carlo simulations,
cancellations between positive and negative contributions can cause the
number of samples required for a fixed precision to grow exponentially
with system size or inverse temperature~\cite{Loh1990,TroyerWiese2005}.
Tensor-network methods face a different limitation in two and higher
dimensions, where contracting the network to evaluate even local
observables can be computationally costly~\cite{Orus2014,Schuch2007}.

Quantum hardware offers a different approach: physically preparing
the Gibbs state and estimating these quantities through repeated
measurements, rather than computing them classically~\cite{Sagastizabal2021}.

Preparing such states is itself challenging, and several strategies
have been developed to address this task. Quantum Metropolis algorithms
extend classical Markov-chain sampling to quantum systems by accepting
proposed transitions between energy eigenstates with probabilities
that depend on the energy difference. Implementations use
quantum phase estimation to resolve these differences, which can
require deep coherent circuits~\cite{Temme2011,Yung2012}. Variational methods optimize a parametrized mixed state or purification,
for example by minimizing the free energy. Their accuracy depends on
the choice of ansatz, the classical optimization, and, for free-energy
objectives, the precision with which the energy and entropy can be
estimated~\cite{Chowdhury2020,Wu2019}. Imaginary-time methods exploit
the fact that applying $e^{-\beta H_S/2}$ to the system half of a
maximally entangled system--ancilla state yields, after normalization,
a purification of the Gibbs state. The nonunitarity of this operator makes it challenging to implement
on quantum hardware, although its action can be approximated through
variational parameter updates or state-dependent unitary
steps~\cite{McArdle2019,Motta2020}.

This work follows a different approach by engineering dissipative
dynamics that drive the system toward the target Gibbs
state~\cite{REF_lindblad_samplers,Ding2025KMS}. In repeated-interaction protocols, auxiliary qubits serve as
a bath. They interact with the system and are then reset or
replaced, producing an effective dissipative
evolution~\cite{Terhal2000,Ciccarello2022}. Such a resettable bath has been used
experimentally to prepare low-energy states of the transverse-field
Ising model~\cite{REF_engineered_bath}. Quasiparticle cooling builds
on this idea by modulating the system--bath coupling in time to
suppress heating processes~\cite{Lloyd2025Quasiparticle}. This
principle also extends to finite-temperature Gibbs-state preparation.
In the weak-coupling regime, thermal-state preparation can be achieved by engineering the system–bath interaction such that the induced transition rates approximately satisfy detailed balance at the target temperature~\cite{REF_protocol}.

In Rydberg-atom arrays, the native van der Waals interaction
$C_6/r^6$ depends on the separation between
atoms~\cite{Beguin2013,REF_rydberg_reviews}. A natural way to generate
a time-dependent coupling between system and bath is therefore to move the bath atoms
while keeping the system atoms fixed. This motivates investigating
whether straight trajectories at constant velocity are sufficient
for thermal-state preparation.

Such trajectories are experimentally motivated by demonstrations
of freely flying neutral atoms~\cite{Hwang2023ThrowCatch} and
controlled Rydberg-atom collisions~\cite{Hwang2025Collisions}.
Discarding bath atoms after each pass and supplying fresh ones
also replaces bath-qubit reset. The central question is whether the coupling generated by these simple trajectories enables accurate Gibbs-state preparation.

The paper is organized as follows.
Section~\ref{sec:flyby} introduces the flyby protocol,
describing the physical setup, the preparation sequence, and
its formulation as a quantum channel.
Section~\ref{sec:trajectory-optimization} derives the detailed-balance
condition on the system--bath interaction, optimizes the
trajectory parameters, and establishes the phase-matching
condition for flybys involving multiple system qubits.
Section~\ref{sec:numerics} presents numerical results for
long-range transverse-field Ising models in one and two
dimensions, and Sec.~\ref{sec:experiment} investigates
the effects of noise on the protocol.
Finally, Secs.~\ref{sec:discussion} and~\ref{sec:disc-conclusion} discuss the findings,
limitations, and possible extensions.

\section{Flyby Protocol}
\label{sec:flyby}

The proposed algorithm exploits features of analog Rydberg atom
devices. The system qubits are encoded in atoms trapped in optical
tweezers at fixed positions and naturally
evolve under the Rydberg Hamiltonian $H_S$. The goal is to prepare these
system qubits in the Gibbs state of $H_S$,
Eq.~\eqref{eq:gibbs}, at a freely chosen temperature. 

At the heart of the protocol, ancilla atoms prepared in their ground
state are physically launched past the system one at a time and interact with
it via the van der Waals interaction as they pass. We refer to these
atoms as bath qubits. While the system qubits remain at their fixed
positions throughout the protocol, each bath qubit moves along a
straight trajectory and is discarded afterwards, as neither
recapture nor measurement is required. We call such a passage of a
bath qubit past the system a flyby. A simple example of a flyby
geometry is illustrated in Fig.~\ref{fig:flyby-overview}(a). Such flybys are repeated over many rounds, with the goal of driving
the system qubits toward the target Gibbs state. The trajectory has to be chosen depending
only on the target temperature and the geometry of the system
qubits, while no diagonalization of the system Hamiltonian is
needed.

In this section, we first describe the physical setup in more
detail, then outline the steps of the protocol and give its
mathematical description.

\subsection{Physical setup}
\label{subsec:flyby-interaction}

In a driven Rydberg-atom array, the Hamiltonian takes the
form~\cite{Bernien2017,REF_rydberg_reviews}
\begin{equation}
    H_{\mathrm{Ryd}}(t)
    = \sum_i \frac{h_i(t)}{2}X_i
      - \sum_i \Delta_i(t)n_i
      + \sum_{i<j}
        \frac{C_6^{\mathrm{Ryd}}}{r_{ij}^6(t)}\,n_i n_j,
    \label{eq:rydberg_hamiltonian}
\end{equation}
where $h_i$ and $\Delta_i$ are the Rabi frequency and
detuning of the drive on atom $i$, $r_{ij}$ is the distance
between atoms $i$ and $j$, and $C_6^{\mathrm{Ryd}}$ is the
van der Waals interaction coefficient. Here,
$n_i=\ket{r_i}\!\bra{r_i}=(I_i+Z_i)/2$ denotes the
Rydberg-state occupation, and $X_i$ and $Z_i$ are Pauli
operators.

For $N_S$ atoms held at fixed positions with time-independent
drive parameters, Eq.~\eqref{eq:rydberg_hamiltonian} directly
defines the time-independent system Hamiltonian $H_S$, whose
Gibbs state we aim to prepare. We refer to these atoms as the
system qubits. The system is initially prepared in the
maximally mixed state, corresponding to infinite temperature,
\begin{equation}
    \rho_0 = \frac{I_S}{2^{N_S}},
    \label{eq:rho0}
\end{equation}
where $I_S$ denotes the identity operator on the system
Hilbert space.

In addition to the system, we use auxiliary bath qubits, which
are encoded in the same type of atoms. Driving a bath atom
resonantly yields, as a special case of
Eq.~\eqref{eq:rydberg_hamiltonian}, the bath Hamiltonian
\begin{equation}
    H_B = \frac{h}{2}X_B,
    \qquad h>0,
    \label{eq:HB}
\end{equation}
where $h$ is the bath excitation gap. Its ground and excited
states are $\ket{g}=\ket{-}$ and $\ket{e}=\ket{+}$, separated
by the energy $h$. Each bath qubit is initialized in its ground
state,
\begin{equation}
    \phi_B = \ket{g}\!\bra{g},
    \label{eq:bath_state}
\end{equation}
which serves as the bath reset state.

\begin{figure}[t]
    \centering
    \includegraphics[
        width=\columnwidth
    ]{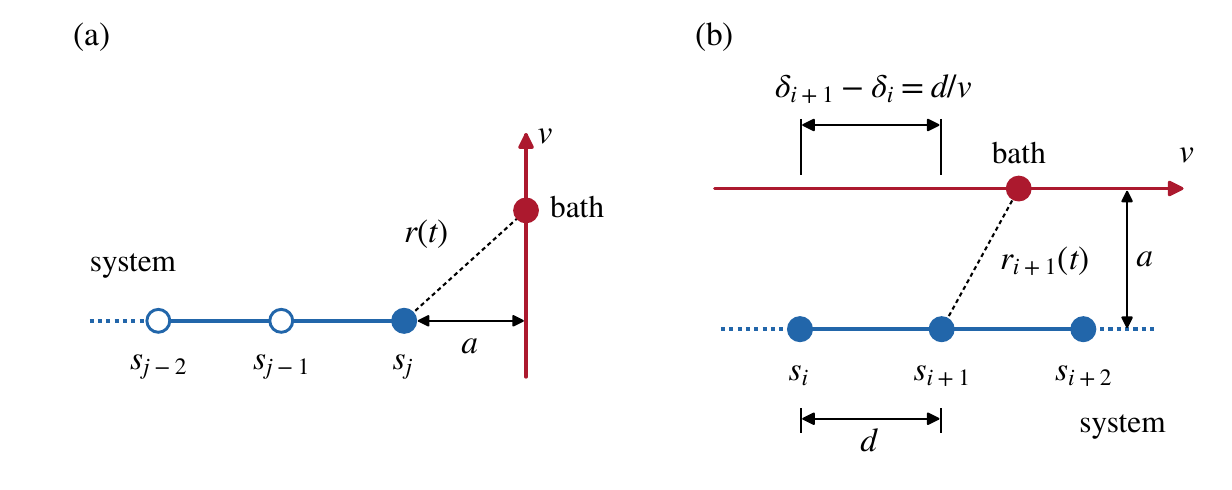}
    \caption{
    \textit{Flyby geometries.}
    A bath atom (red) moves along a straight trajectory
    at constant velocity $v$ past an array of stationary
    system atoms (blue).
    (a)~Perpendicular flyby past the end site of a chain.
    (b)~Parallel flyby along a chain, allowing a single
    bath atom to interact sequentially with several
    system atoms. The closest-approach distance is
    denoted by $a$ and the instantaneous separation
    by $r(t)$. Filled and open blue symbols indicate
    system atoms with appreciable and negligible
    coupling to the bath atom, respectively.
    }
    \label{fig:flyby-overview}
\end{figure}

The key ingredient of the protocol is the motion of the bath
qubit, which generates the system--bath interaction. 
We first consider the simplest case in which one bath qubit interacts with a single system qubit. Such a geometry is illustrated in Fig.~\ref{fig:flyby-overview}(a), in which the bath qubit passes perpendicularly to a system chain near its end site $j$.
The atom moves at constant speed $v>0$, with closest
approach to the system $a>0$ at time $t=0$. Hence, in this geometry the trajectory is uniquely determined by
the closest-approach distance $a$ and the velocity $v$.
We assume that the remaining system sites are sufficiently
distant for their couplings to the bath atom to be neglected.
As shown in Appendix~\ref{app:app_rydberg}, the native
Rydberg occupation--occupation interaction $n_{S,j}n_B$
does not directly realize the coupling required by the
protocol. Applying suitable local detunings compensates
the additional single-qubit terms, yielding an effective
$Z_{S,j}\otimes Z_B$ interaction.

The resulting interaction Hamiltonian is
\begin{equation}
\begin{aligned}
    V(t) &= f_{\mathrm{fb}}(t)\,Z_{S,j}\otimes Z_B,\\
    f_{\mathrm{fb}}(t)
    &= \frac{C_6}{r(t)^6}
     = \frac{C_6}{\left(a^2+v^2t^2\right)^3},
\end{aligned}
\label{eq:flyby-interaction}
\end{equation}
where $r(t)=\sqrt{a^2+v^2t^2}$ is the distance between
the bath atom and site $j$, $C_6=C_6^{\mathrm{Ryd}}/4>0$ is the coefficient
of the effective $ZZ$ coupling, and $Z_{S,j}$ and $Z_B$
are Pauli operators acting on the system site and bath
qubit, respectively.

A convenient measure of the overall strength of a flyby is the
integrated coupling strength
\begin{equation}
    \theta
    = \int_{-\infty}^{\infty}\mathrm{d}t\,f_{\mathrm{fb}}(t)
    = \frac{3\pi C_6}{8va^5}.
    \label{eq:theta}
\end{equation}
It sets how strongly a single flyby interacts with the system.

\subsection{Protocol}
\label{subsec:experimental-sequence}

The protocol consists of repeated interactions between
the system and fresh bath qubits. For a prescribed
inverse temperature $\beta$, the bath gap and trajectory
parameters are chosen as described in
Sec.~\ref{sec:trajectory-optimization}.
The system is initially prepared in the maximally mixed
state $\rho_0$ of Eq.~\eqref{eq:rho0}.
Each round then consists of three stages.

\begin{enumerate}
    \item \textit{Flyby.}
    A fresh bath atom is prepared in its ground state
    $\ket{g}$ and launched along the optimized trajectory.
    The system and bath evolve jointly under their
    respective Hamiltonians and the time-dependent
    interaction in Eq.~\eqref{eq:flyby-interaction}. The system
    Hamiltonian $H_S$ remains active throughout the
    flyby.

    \item \textit{Bath removal.}
    Once the bath atom has left the interaction region
    and its coupling to the system has become
    negligible, it is discarded without recapture or
    measurement.

    \item \textit{Free evolution.}
    The system evolves freely under $H_S$ for a
    randomly sampled duration $s$, drawn independently
    in each round from an exponential distribution
    with mean $\bar{s}$. This randomization suppresses
    coherences between distinct energy eigenspaces
    upon averaging~\cite{REF_protocol}.
\end{enumerate}

These three stages are repeated to drive the system toward a
stationary state. No intermediate system
measurements are required. Finally, the system is
measured in the desired basis to sample from the
prepared approximate Gibbs state.

\subsection{Quantum channel}
\label{subsec:quantum-channel}

We now express one round of the flyby protocol as a
quantum channel acting on the system. During the flyby,
the joint evolution of the system and bath is generated
by the time-dependent Hamiltonian
\begin{equation}
    H_{\mathrm{tot}}(t)
    = H_S\otimes I_B
      + I_S\otimes H_B
      + V(t),
    \label{eq:Htot}
\end{equation}
where $H_B$ and $V(t)$ are given by
Eqs.~\eqref{eq:HB} and~\eqref{eq:flyby-interaction}, respectively,
and $I_S$ ($I_B$) denotes the identity operator on the system
(bath) Hilbert space.

Let $t_0$ and $t_f$ denote the beginning and end of
the flyby, chosen such that the system--bath interaction
is negligible outside this interval. The corresponding
joint evolution is described by the unitary
\begin{equation}
    U(t_f,t_0)
    = \mathcal{T}\exp\!\left[
        -i\int_{t_0}^{t_f}\mathrm{d}t\,
        H_{\mathrm{tot}}(t)
      \right],
    \label{eq:collision-unitary}
\end{equation}
where $\mathcal{T}$ denotes time ordering.

At the beginning of each round, the system and bath
are uncorrelated, with joint state $\rho\otimes\phi_B$,
where $\rho$ is the current system state and $\phi_B$ is the
bath reset state of Eq.~\eqref{eq:bath_state}. Discarding
the bath qubit after the flyby gives the reduced
system state
\begin{equation}
    \mathcal{E}(\rho)
    = \operatorname{Tr}_B\!\left[
        U(\rho\otimes\phi_B)U^\dagger
      \right],
    \label{eq:collision-channel}
\end{equation}
where we have abbreviated $U=U(t_f,t_0)$.

Including the subsequent free evolution under $H_S$
and averaging over its random duration $s$, one
complete round is described by the quantum channel
\begin{equation}
    \Phi(\rho)
    = \mathbb{E}_s\!\left[
        e^{-iH_Ss}\,
        \mathcal{E}(\rho)\,
        e^{iH_Ss}
      \right].
    \label{eq:round-channel}
\end{equation}
After $k$ rounds, the averaged system state is
therefore
\begin{equation}
    \rho_k = \Phi^k(\rho_0).
    \label{eq:iterated-channel}
\end{equation}
Assuming that the channel $\Phi$ is mixing~\cite{Burgarth2013},
the system converges to a unique stationary state
$\rho_\infty$ independently of the initial state,
\begin{equation}
    \Phi(\rho_\infty) = \rho_\infty,
    \qquad
    \lim_{k\to\infty}\rho_k = \rho_\infty.
\end{equation}

Our objective is to choose the trajectory of the bath
atom such that the stationary state of the resulting
quantum channel approximates the Gibbs state at the
prescribed inverse temperature $\beta$,
\begin{equation}
    \rho_\infty \approx \rho_\beta.
    \label{eq:thermalization-objective}
\end{equation}
In the following section, we derive how the trajectory
determines the transition probabilities between energy
eigenstates of $H_S$ and use the detailed-balance
condition to optimize the flyby parameters.

\section{Trajectory Optimization}
\label{sec:trajectory-optimization}

The trajectory of the bath atom determines the coupling envelope
and hence the probabilities for the system to gain or lose energy
during a flyby. For a prescribed inverse temperature $\beta$, we
choose the trajectory so that these probabilities approximate
classical detailed balance over the relevant system transition
energies. We first consider a flyby coupling the bath atom to a
single system site, as in Fig.~\ref{fig:flyby-overview}(a), and
then extend the analysis to trajectories along which the bath
atom interacts with several sites, as in
Fig.~\ref{fig:flyby-overview}(b).

\subsection{Transition probabilities and detailed balance}
\label{subsec:transition-probabilities}

Let $\ket{\phi_a}$ denote an eigenstate of $H_S$ with energy $E_a$.
The probability of a transition from $\ket{\phi_b}$ to
$\ket{\phi_a}$ in one round is
\begin{equation}
\begin{aligned}
    P_{a\leftarrow b}
    &= \bra{\phi_a}
       \Phi\bigl(\ket{\phi_b}\!\bra{\phi_b}\bigr)
       \ket{\phi_a},
\end{aligned}
\label{eq:channel-transition-prob}
\end{equation}
where $\Phi$ is the one-round channel defined in
Sec.~\ref{subsec:quantum-channel}. The free evolution under $H_S$
for a random time can be ignored here, since it leaves the
populations in the energy eigenbasis unchanged for any duration
$s$.

For the stationary state of $\Phi$ to approximate the target
Gibbs state, we first consider the stationarity of its energy
populations. We impose classical detailed
balance~\cite{LevinPeres2017,BreuerPetruccione2002},
\begin{equation}
    P_{a\leftarrow b}\,p_b^{(\beta)}
    = P_{b\leftarrow a}\,p_a^{(\beta)},
    \label{eq:detailed_balance}
\end{equation}
where the Gibbs populations are
\begin{equation}
    p_j^{(\beta)} = \frac{e^{-\beta E_j}}{\mathcal{Z}_\beta}.
    \label{eq:boltzmann}
\end{equation}
This condition ensures equal probability flows between each pair
of energy eigenstates. The Gibbs population distribution is
therefore a fixed point of the population dynamics, since
\begin{equation}
    \sum_b P_{a\leftarrow b}\,p_b^{(\beta)}
    = p_a^{(\beta)}\sum_b P_{b\leftarrow a}
    = p_a^{(\beta)},
    \label{eq:classical_detailed_balance}
\end{equation}
where the last equality follows from conservation of total
probability, $\sum_b P_{b\leftarrow a}=1$.

For two states separated by an energy $\omega=E_b-E_a>0$,
detailed balance fixes the ratio of downward to upward transition
probabilities whenever both are nonzero,
\begin{equation}
    \frac{P_{a\leftarrow b}}{P_{b\leftarrow a}}
    = \frac{p_a^{(\beta)}}{p_b^{(\beta)}}
    = e^{\beta\omega}.
    \label{eq:omega_ab}
\end{equation}

We now evaluate the transition probabilities for a single-site flyby with
interaction $V(t)=f_{\mathrm{fb}}(t)Z_{S,j}\otimes Z_B$. In the weak-coupling regime $\theta \ll 1$, where $\theta$
denotes the integrated coupling strength defined in
Eq.~\eqref{eq:theta}, we expand the interaction-picture
channel of a single flyby to second order in $\theta$,
following Ref.~\cite{REF_protocol}. The leading nonvanishing
correction to the identity channel has the Lindblad
form~\cite{Gorini1976,Lindblad1976}. The corresponding
transition probabilities are given by
\begin{equation}
\begin{aligned}
    P_{a\leftarrow b}
    &= |z_j|^2\,|\bar{f}_h(\omega)|^2
       + \mathcal{O}(\theta^4),\\
    P_{b\leftarrow a}
    &= |z_j|^2\,|\bar{f}_h(-\omega)|^2
       + \mathcal{O}(\theta^4),
\end{aligned}
\label{eq:transition_prob}
\end{equation}
where $z_j = \langle\phi_a|Z_{S,j}|\phi_b\rangle$ and
$\bar{f}_h(\omega)$ is the shifted Fourier transform of the
interaction envelope,
\begin{equation}
    \bar{f}_h(\omega)
    = \int_{-\infty}^{\infty}\mathrm{d}t\,
      e^{-i(\omega-h)t}f_{\mathrm{fb}}(t).
    \label{eq:fbar}
\end{equation}
A derivation of the Lindblad form and of the corresponding
transition probabilities for a more general case is provided in Appendix~\ref{sec:app_derivation}.
Since the system coupling operator is Hermitian, its squared
matrix elements are identical for forward and reverse
transitions. For transitions with nonzero leading-order
probabilities, detailed balance therefore reduces, to leading
order in $\theta$, to the condition
\begin{equation}
    \frac{|\bar{f}_h(\omega)|^2}
         {|\bar{f}_h(-\omega)|^2}
    = e^{\beta\omega}.
    \label{eq:pulse_detailed_balance}
\end{equation}

When classical detailed balance holds to leading order,
the stationary populations agree with the Gibbs populations
up to corrections of order $\mathcal{O}(\theta^2)$. The interaction can
also generate coherences between energy eigenstates. The random free evolution in Sec.~\ref{subsec:experimental-sequence}
suppresses coherences between distinct energy eigenspaces upon
averaging~\cite{Boixo2009,REF_protocol}. The accuracy of the prepared state thus depends both on
finite-coupling effects, which arise from higher-order
corrections in $\theta$, and on how closely the flyby envelope
satisfies the detailed-balance condition in
Eq.~\eqref{eq:pulse_detailed_balance}.

\subsection{Optimization of the characteristic interaction time}
\label{subsec:trajectory-optimization}

We now specialize the preceding analysis to the flyby
interaction defined in Eq.~\eqref{eq:flyby-interaction},
whose temporal profile is determined by the trajectory
of the bath qubit.

\paragraph{Detailed balance of the flyby interaction.}
Introducing the characteristic interaction time $\tau=a/v$ and
using the integrated coupling strength $\theta=3\pi C_6/(8va^5)$
from Eq.~\eqref{eq:theta}, we obtain the shifted Fourier transform
of the flyby envelope defined in Eq.~\eqref{eq:flyby-interaction} as
\begin{equation}
\begin{aligned}
    \bar{f}_h(\omega)
    &= \int_{-\infty}^{\infty}\mathrm{d}t\,
       e^{-i(\omega-h)t}f_{\mathrm{fb}}(t) \\
    &= \theta\,P\!\left(\tau|\omega-h|\right)
       e^{-\tau|\omega-h|},
\end{aligned}
\label{eq:flyby-fourier-normalized}
\end{equation}
where $P(x)=1+x+x^2/3$.

For a transition between energy eigenstates with energy difference $\omega = E_b - E_a > 0$, we define
the ratio of downward to upward transition probabilities of one flyby
iteration as
\begin{equation}
\begin{aligned}
    D_{\tau,h}(\omega)
    &\equiv
    \frac{|\bar{f}_h(\omega)|^2}
         {|\bar{f}_h(-\omega)|^2}\\[4pt]
    &= \frac{P^2\!\left(\tau|\omega-h|\right)}
             {P^2\!\left(\tau|\omega+h|\right)}
       \,e^{2\tau\left(|\omega+h|-|\omega-h|\right)}.
\end{aligned}
\label{eq:flyby-detailed-balance}
\end{equation}
To satisfy detailed balance,
Eq.~\eqref{eq:pulse_detailed_balance}, this ratio must obey
\begin{equation}
    D_{\tau,h}(\omega)=e^{\beta\omega}.
    \label{eq:flyby-detailed-balance-target}
\end{equation}
The integrated coupling strength $\theta$ cancels from the ratio,
leaving $\tau$ as the adjustable parameter for a fixed bath gap $h$.

The flyby envelope cannot satisfy this condition at all positive
frequencies. As follows directly from
Eq.~\eqref{eq:flyby-detailed-balance}, the ratio of downward
to upward transition probabilities saturates at large $\omega$.
In particular, for finite $\tau,h>0$,
\begin{equation}
    \lim_{\omega\to\infty} D_{\tau,h}(\omega)
    = e^{4\tau h},
    \label{eq:flyby-high-frequency-limit}
\end{equation}
whereas the target ratio $e^{\beta\omega}$ grows exponentially
in this limit for $\beta>0$. Consequently, detailed balance is
necessarily violated at sufficiently high transition energies.
However, as follows from Eq.~\eqref{eq:transition_prob}, the system only exchanges energy through transitions
allowed by its spectrum and coupling operator. It therefore suffices to satisfy detailed
balance at the corresponding transition frequencies. Writing the
system energy eigenstates as $\ket{\phi_a}$ with energies $E_a$,
the relevant positive Bohr frequencies are
\begin{equation}
    \mathcal{B}_{\mathrm{rel}}
    = \bigl\{
        E_b-E_a>0 :
        \bra{\phi_a}Z_{S,j}\ket{\phi_b}\neq0
      \bigr\}.
    \label{eq:bohr-frequencies}
\end{equation}
A nonzero matrix element indicates that the flyby interaction can connect the two energy eigenstates.

Since determining the relevant transition frequencies and matrix
elements generally requires diagonalizing $H_S$, we optimize over
a continuous interval,
\begin{equation}
    \Omega_{\mathrm{rel}}
    = [0,\omega_{\max}],
    \label{eq:relevant-interval}
\end{equation}
where $\omega_{\max}$ is chosen such that the interval
contains all transitions with nonnegligible weight.

\paragraph{Optimization of the characteristic interaction time.}
We determine the optimal characteristic interaction time
$\tau_\star$ by minimizing the largest logarithmic deviation
from detailed balance over $\Omega_{\mathrm{rel}}$:
\begin{equation}
    \tau_\star
    = \operatorname*{arg\,min}_{\tau>0}
      \sup_{\omega\in\Omega_{\mathrm{rel}}}
      \bigl|\log D_{\tau,h}(\omega)-\beta\omega\bigr|.
    \label{eq:tau-optimization}
\end{equation}
This objective measures the multiplicative error in the
transition-probability ratio and remains sensitive to deviations when the
target factor $e^{\beta\omega}$ is small.

Once $\tau_\star$ is determined, the trajectory is uniquely
specified for a fixed integrated coupling strength $\theta$
via Eq.~\eqref{eq:theta}:
\begin{equation}
    a = \left(\frac{3\pi C_6\,\tau_\star}{8\theta}\right)^{1/6},
    \qquad
    v = \left(\frac{3\pi C_6}{8\theta\,\tau_\star^5}\right)^{1/6}.
    \label{eq:flyby-a-v}
\end{equation}

\paragraph{Choice of parameters.}
The bath gap $h$, the integrated coupling strength $\theta$, and the upper transition bound
$\omega_{\max}$ remain free. Together they govern both the accuracy of the
prepared state and the convergence speed: a larger bath gap, a smaller
integrated coupling strength, and a broader transition interval increase the accuracy but
slow down convergence. Their effect on the error and the convergence speed
is discussed in Sec.~\ref{subsec:disc-accvsspeed} and quantified in
Appendix~\ref{app:flyby_parameters}.

\subsection{Multi-site flyby}
\label{subsec:multisite-flyby}

A single bath qubit can also interact sequentially with several
system sites along its trajectory, as illustrated in
Fig.~\ref{fig:flyby-overview}(b). For sites with the same closest
approach, the interaction envelopes differ only by temporal
offsets $\delta_i$:
\begin{equation}
    V(t)
    = \sum_{i=1}^{N_S}
      f_{\mathrm{fb}}(t+\delta_i)\,Z_{S,i}\otimes Z_B.
    \label{eq:multisite-interaction}
\end{equation}
Each envelope has the same form as the single-site flyby
in Eq.~\eqref{eq:flyby-interaction}, with the closest approach
to site $i$ occurring at $t=-\delta_i$. The bath Hamiltonian
and initial state are unchanged.

As for the single-site flyby, we ensure that classical detailed balance,
Eq.~\eqref{eq:detailed_balance}, is satisfied by examining the
transition probabilities between system energy eigenstates. For a pair of system energy eigenstates $\ket{\phi_a}$ and
$\ket{\phi_b}$ with energy difference $\omega = E_b - E_a > 0$
and coupling matrix elements $z_i = \bra{\phi_a}Z_{S,i}\ket{\phi_b}$,
we derive the following downward and upward transition
probabilities to leading nonvanishing order in $\theta$,
\begin{align}
    P_{a\leftarrow b}
    &= |\bar{f}_h(\omega)|^2
       \Bigl|\sum_i e^{-i(h-\omega)\delta_i}z_i\Bigr|^2,
    \label{eq:multisite-W-down}\\
    P_{b\leftarrow a}
    &= |\bar{f}_h(-\omega)|^2
       \Bigl|\sum_i e^{+i(h+\omega)\delta_i}z_i\Bigr|^2.
    \label{eq:multisite-W-up}
\end{align}
Here, $\bar{f}_h$ is the shifted Fourier transform defined in Eq.~\eqref{eq:fbar}, given in closed form in Eq.~\eqref{eq:flyby-fourier-normalized}. The sums describe
interference between transition amplitudes generated at
different sites.

For nonzero paired transition probabilities, detailed balance
requires
\begin{equation}
\begin{aligned}
    \frac{P_{a\leftarrow b}}{P_{b\leftarrow a}}
    &= D_{\tau,h}(\omega)
       \frac{\left|\sum_i e^{-i(h-\omega)\delta_i} z_i\right|^2}
            {\left|\sum_i e^{+i(h+\omega)\delta_i} z_i\right|^2}
    \overset{!}{=} e^{\beta\omega},
\end{aligned}
\label{eq:multisite-detailed-balance}
\end{equation}
where $D_{\tau,h}(\omega)$ is the single-site detailed-balance
ratio defined in Eq.~\eqref{eq:flyby-detailed-balance}.
Thus, a multi-site flyby introduces a geometric interference
factor in addition to the single-site detailed-balance ratio.

The key result of our multi-site analysis is that the additional
interference factor can be eliminated from the detailed-balance
ratio by an appropriate choice of the trajectory and bath gap. Specifically,
we derive the following sufficient phase-matching condition,
\begin{equation}
    h(\delta_i-\delta_j)\in\pi\mathbb{Z}
    \quad\text{for all interacting sites }i,j.
    \label{eq:multisite-phase-condition}
\end{equation}
Importantly, this condition is independent of both the system
transition energies and the coupling matrix elements. It
therefore applies simultaneously to all accessible transitions
without requiring knowledge of the system spectrum.

Under this condition, the relative phase $e^{2ih\delta_i}$
between the upward and downward site amplitudes is the same
at every site. The two sums in
Eq.~\eqref{eq:multisite-detailed-balance} therefore differ
only by an overall phase. In Appendix~\ref{sec:app_derivation}, we provide a detailed
derivation of both the multi-site transition probabilities
and the phase-matching condition.

For a bath qubit moving parallel to an equally spaced chain
with speed $v$ and lattice spacing $d$, adjacent sites are
passed a time $d/v$ apart. The phase-matching condition then
reduces to
\begin{equation}
    \frac{hd}{v}\in\pi\mathbb{Z}.
    \label{eq:multisite-phase-condition-chain}
\end{equation}

Whenever the phase-matching condition is satisfied, the common
interference factor cancels from the ratio for all transitions
with nonzero leading-order probabilities. The ratio thus
reduces to $D_{\tau,h}(\omega)$, allowing us to directly
extend the single-site trajectory optimization in
Eq.~\eqref{eq:tau-optimization} to multi-site flybys.

Interference nevertheless affects the magnitude of the
individual transition probabilities. Destructive interference
can suppress individual transitions and slow convergence.
If transitions are
canceled completely, a unique stationary state is no longer guaranteed.

\section{Numerical Results}
\label{sec:numerics}

In this section, we numerically investigate the flyby protocol
introduced in Sec.~\ref{sec:flyby} using the trajectories optimized
according to the procedure described in Sec.~\ref{sec:trajectory-optimization}. We first consider a four-qubit
chain subject to perpendicular flybys and examine detailed balance
and convergence to the Gibbs state. We then study the parallel
flyby, in which a single bath qubit passes several sites in one
round, and test the phase condition derived in
Sec.~\ref{subsec:multisite-flyby}. We compare the two geometries
in terms of the number of rounds required for convergence.
Finally, we combine both geometries on a two-dimensional lattice
and evaluate the accuracy of thermal observables over a range of
temperatures and coupling strengths.

The native Rydberg interaction, Eq.~\eqref{eq:rydberg_hamiltonian},
couples the atoms through the occupation operators $n_in_j$. While a
$ZZ$ coupling between system and bath qubits realizes the protocol, an
$n_in_j$ coupling does not. For simplicity, we therefore consider a $ZZ$
interaction between all qubits and discuss an implementation based on
the native $n_in_j$ interaction in Appendix~\ref{app:app_rydberg}.
The system is thus described by the transverse-field Ising Hamiltonian
\begin{equation}
    H_S=\sum_{i<j}\frac{C_6}{r_{ij}^6}\,Z_iZ_j-g\sum_{i}X_i ,
    \label{eq:num-ising}
\end{equation}
where $r_{ij}$ is the distance between atoms $i$ and $j$, and the lattice
spacing $d$ fixes the nearest-neighbor coupling $J=C_6/d^6$. In the
simulations, all pairwise interactions are taken into account, including
the long-range tails beyond nearest neighbors. We set the transverse field to $g=1\,\mathrm{rad}/\mu\mathrm{s}$
throughout and use the
optimization interval $\Omega_{\rm rel}=[0,6]\,\mathrm{rad}/\mu\mathrm{s}$
and a mean free-evolution time of $\bar{s}=1\,\mu\mathrm{s}$. The number of rounds is chosen such that the stationary state is reached.

For the numerical simulations, we use two complementary approaches to
propagate the system. In the first, the density-matrix approach, the
system state is evolved through each collision according to
Eq.~\eqref{eq:app-collision-channel}, which gives the exact state $\rho_k$
after every round $k$. Expectation values follow directly as
$\langle O\rangle_k=\Tr(\rho_k O)$. Each simulation run then corresponds
to a single realization of the random free-evolution times. In the second, the quantum-trajectory approach~\cite{Dalibard1992,Daley2014}, the system is kept in a
pure state, the bath is projected onto its basis states after each
collision, and the channel is recovered by averaging over $M$
trajectories. Expectation values are then estimated as
\begin{equation}
    \langle O\rangle_k=\frac{1}{M}\sum_{m=1}^{M}
    \bra{\psi_k^{(m)}}O\ket{\psi_k^{(m)}} ,
    \label{eq:num-trajectory-average}
\end{equation}
where $\ket{\psi_k^{(m)}}$ is the state of trajectory $m$ after round $k$,
with a statistical error given by the standard error over the
trajectories. This approach reaches larger systems and incorporates the
noise of Sec.~\ref{sec:experiment}. We use the density-matrix approach for the benchmark in
Sec.~\ref{subsec:num-perpendicular} and the test of the phase condition
in Fig.~\ref{fig:num-coherence}, and the quantum-trajectory approach for
all other simulations.

\subsection{Perpendicular flyby on a four-qubit chain}
\label{subsec:num-perpendicular}
\begin{table}[t]
    \centering
    \begin{tabular}{ccccc}
        \hline\hline
        $\beta$ & $\tau_\star$ ($\mu$s) & $a$ ($\mu$m) & $v$ ($\mu$m/$\mu$s) & $\varepsilon$ \\
        \hline
        $0.1$ & $0.119$ & $8.87$  & $74.3$ & $0.008$ \\
        $0.4$ & $0.267$ & $10.14$ & $38.0$ & $0.058$ \\
        $0.7$ & $0.381$ & $10.76$ & $28.3$ & $0.119$ \\
        $1.0$ & $0.483$ & $11.20$ & $23.2$ & $0.183$ \\
        \hline\hline
    \end{tabular}
    \caption{\textit{Optimized perpendicular flybys.} Characteristic
    interaction time $\tau_\star$, closest distance $a$, velocity $v$ and
    detailed-balance mismatch $\varepsilon$ for the runs of
    Fig.~\ref{fig:num-convergence}.}
    \label{tab:num-flyby}
\end{table}
To verify that the optimized trajectories of
Sec.~\ref{subsec:trajectory-optimization} reproduce detailed balance and
prepare the Gibbs state, we simulate an open chain of $N_S=4$ atoms with
$J=1\,\mathrm{rad}/\mu\mathrm{s}$. In each round, one bath qubit crosses the chain perpendicularly, midway between two randomly chosen
neighboring atoms [Fig.~\ref{fig:num-geometry-speed}(c)], so that both atoms are passed simultaneously and the
phase condition, Eq.~\eqref{eq:multisite-phase-condition}, holds
trivially. This geometry is chosen to minimize couplings to sites other
than the two targeted ones, so that the dynamics is dominated by the
optimized interaction. We
fix $h=6\,\mathrm{rad}/\mu\mathrm{s}$, $\theta=0.25$ and optimize the trajectory separately for
each target temperature. The resulting parameters are listed in
Table~\ref{tab:num-flyby}, together with the remaining mismatch
$\varepsilon=\sup_{\omega\in\Omega_{\mathrm{rel}}}|\log D_{\tau_\star,h}(\omega)-\beta\omega|$ obtained from the optimization in Eq.~\eqref{eq:tau-optimization}.

\begin{figure*}[t]
    \centering
    \includegraphics[width=\textwidth]{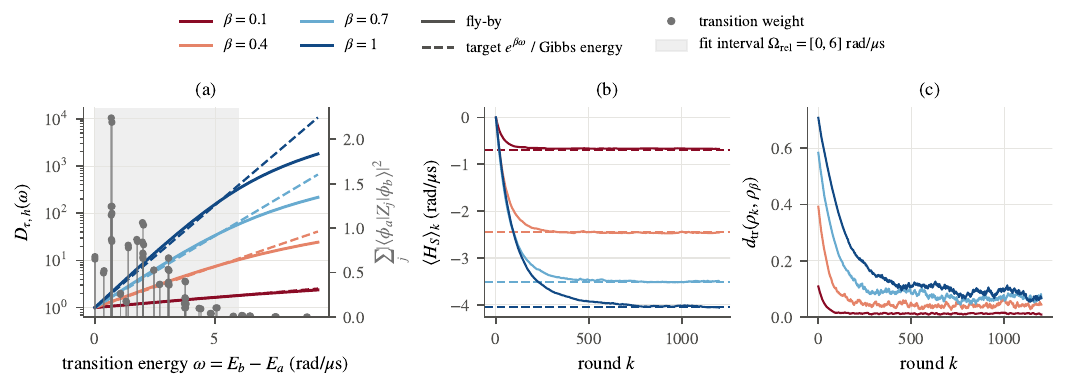}
    \caption{%
        \textit{Thermalization of a four-qubit chain by perpendicular
        flybys.} In each round, a single bath qubit crosses the chain
        midway between two randomly chosen neighboring atoms, with the
        flyby optimized separately for each target temperature.
        (a)~Ratio of downward to upward transition probabilities
        $D_{\tau_\star,h}(\omega)$ of the optimized flyby (solid lines) and
        detailed-balance target $e^{\beta\omega}$ (dashed lines). The shaded
        region marks the fit interval $\Omega_{\mathrm{rel}}$, and stems
        (right axis) show the transition weights of the system.
        (b)~Energy $\langle H_S\rangle_k$ after round $k$ (solid lines) and
        Gibbs energy (dashed lines).
        (c)~Trace distance $d_{\mathrm{tr}}(\rho_k,\rho_\beta)$ to the Gibbs
        state after round $k$. %
    }
    \label{fig:num-convergence}
\end{figure*}

In Fig.~\ref{fig:num-convergence}(a), we compare the ratio of downward to
upward transition probabilities, $D_{\tau_\star,h}(\omega)$, with the
target $e^{\beta\omega}$. Inside $\Omega_{\mathrm{rel}}$, the flyby
follows the target closely, with a mismatch that grows with $\beta$.
Beyond $\omega_{\max}$, the ratio falls below the target, as expected
from the saturation in Eq.~\eqref{eq:flyby-high-frequency-limit}. This deviation is of little consequence here, since almost all
of the transition weight lies within the optimization interval
$\Omega_{\mathrm{rel}}=[0,6]\,\mathrm{rad}/\mu\mathrm{s}$.

Next, we examine the convergence of the system toward the Gibbs state as
the number of rounds is increased. Figure~\ref{fig:num-convergence}(b) shows
the energy $\langle H_S\rangle_k$ after round $k$ for four target
temperatures. We observe that the energy accurately converges toward the
thermal value in all cases, with a late-time deviation of at most
$0.03\,\mathrm{rad}/\mu\mathrm{s}$. Relaxation takes about $100$ rounds at $\beta=0.1$ and several hundred rounds at $\beta=1$. As a more stringent measure, we consider the trace distance between the state $\rho_k$ after round $k$ and the Gibbs state, $d_{\mathrm{tr}}(\rho_k,\rho_\beta)=\tfrac12\Tr\lvert\rho_k-\rho_\beta\rvert$,
which takes values in the range $[0,1]$.
As shown in Fig.~\ref{fig:num-convergence}(c), it decreases below
$10^{-1}$, where it fluctuates visibly from round to round due to the
randomly sampled free-evolution times. The residual
error grows toward lower temperatures, consistent
with the increasing detailed-balance mismatch $\varepsilon$ in
Table~\ref{tab:num-flyby}.

\subsection{Parallel flyby and phase condition}
\label{subsec:num-parallel}

\begin{figure}[t]
    \centering
    \includegraphics[width=\columnwidth]{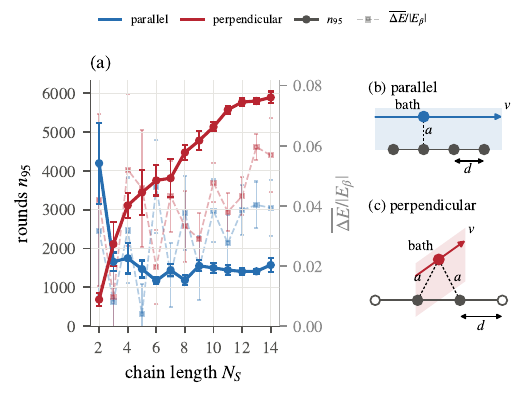}
       \caption{%
        \textit{Convergence speed of the parallel and perpendicular flyby.}
        (a)~Number of rounds $n_{95}$ needed to converge,
        Eq.~\eqref{eq:n95} (solid lines, left axis), and relative late-time
        energy error $\overline{\Delta E}/\lvert E_\beta\rvert$ (dashed
        lines, right axis) as a function of chain length $N_S$, for the
        parallel (blue) and perpendicular (red) geometry. Error bars indicate the statistical uncertainty over the
        quantum trajectories.
        (b,c)~Sketch of the two geometries. In the parallel geometry, the
        bath qubit flies along the chain at height $a$ and passes every site;
        in the perpendicular geometry, it crosses the chain midway between
        two neighboring sites, at distance $a$ from both.%
    }
    \label{fig:num-geometry-speed}
\end{figure}

To test the parallel flyby and its phase condition
(Sec.~\ref{subsec:multisite-flyby}), we simulate an open chain of
$N_S=4$ atoms with $J=0.5\,\mathrm{rad}/\mu\mathrm{s}$. In
each round, one bath qubit flies parallel to the chain at height $a$
above its axis [Fig.~\ref{fig:num-geometry-speed}(b)], so that it passes
all sites one after another, separated by the time delay $ d/v$.
Unlike in the perpendicular geometry, where the bath qubit couples to one
or two neighboring sites simultaneously, the bath now couples to every
site of the chain in a single round, one after another. The contributions from different sites, however,
interfere, and detailed balance is recovered only when the phase
condition, Eq.~\eqref{eq:multisite-phase-condition-chain}, is satisfied.
We fix $\beta=0.9$ and $\theta=0.25$, and scan the
bath gap over $h\in[0.1,25]\,\mathrm{rad}/\mu\mathrm{s}$. For each $h$,
$\tau_\star$ and hence $v$ are optimized anew, which changes the phase
$h d/(\pi v)$.

\begin{figure}[t]
    \centering
    \includegraphics[width=\columnwidth]{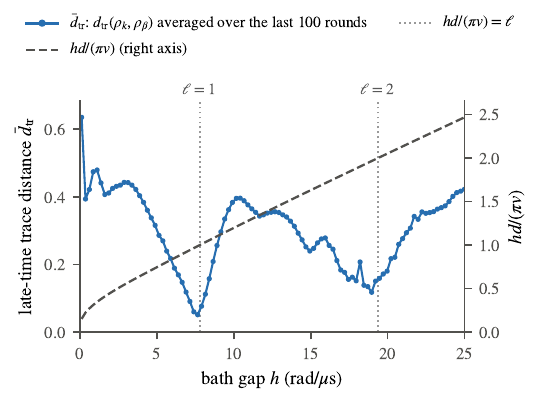}
    \caption{%
        \textit{Phase condition of the parallel flyby.} A single bath qubit
        flies along a four-qubit chain and passes every site in each round.
        Left axis: late-time trace distance $\bar d_{\mathrm{tr}}$ to the
        Gibbs state as a function of the bath gap $h$, with the flyby
        re-optimized for each $h$. Right axis: phase $h d/(\pi v)$
        accumulated by the bath qubit between neighboring sites (dashed
        line).%
    }
    \label{fig:num-coherence}
\end{figure}

The results are shown in Fig.~\ref{fig:num-coherence}, where the
late-time error $\bar d_{\mathrm{tr}}$ is the trace distance
$d_{\mathrm{tr}}(\rho_k,\rho_\beta)$ averaged over the last $100$ rounds
of the run. The late-time error depends strongly on
$h$ and shows two pronounced dips, which coincide with the phase-matched
points $h d/(\pi v)=1$ and $2$ of
Eq.~\eqref{eq:multisite-phase-condition-chain}. Away from these points,
the error is several times larger. This numerically supports the prediction that the parallel flyby
thermalizes the chain efficiently only when the phase condition is
fulfilled.

We now compare the convergence speed of the phase-matched parallel flyby
with the perpendicular flyby
[Fig.~\ref{fig:num-geometry-speed}(b,c)]. To keep the two geometries
comparable, both geometries use the same trajectory parameters. We consider chains
of $N_S=2$ to $14$ atoms with $J=1\,\mathrm{rad}/\mu\mathrm{s}$ at
$\beta=0.5$, with $\theta=0.15$. The bath gap
$h=16.36\,\mathrm{rad}/\mu\mathrm{s}$ is fixed by the first phase-matched
point, $h d/(\pi v)=1$, which gives
$\tau_\star=0.209\,\mu\mathrm{s}$, $a=10.60\,\mu\mathrm{m}$ and
$v=50.83\,\mu\mathrm{m}/\mu\mathrm{s}$. The dynamics is simulated with the quantum-trajectory approach, and each
run consists of $10000$ rounds, averaged over $500$ quantum trajectories.

To quantify the convergence speed, we consider the energy
$E_k=\langle H_S\rangle_k$ after round $k$, averaged over the quantum
trajectories according to Eq.~\eqref{eq:num-trajectory-average}. With $E_{\mathrm{late}}$ the
mean of $E_k$ over the last $100$ rounds of the run, we define $n_{95}$ as the
first round at which
\begin{equation}
    \lvert E_k - E_{\mathrm{late}}\rvert
    \le 0.05\,\lvert E_0 - E_{\mathrm{late}}\rvert ,
    \label{eq:n95}
\end{equation}
i.e., the number of rounds after which $95\%$ of the relaxation toward the
stationary state has taken place. Since $n_{95}$ measures convergence to
the stationary state rather than to $\rho_\beta$, we complement it by the
relative late-time energy error $\overline{\Delta E}/\lvert E_\beta\rvert$,
where $\overline{\Delta E}$ is the mean of $\lvert E_k-E_\beta\rvert$ over
the last $100$ rounds and $E_\beta=\Tr(\rho_\beta H_S)$ is the Gibbs
energy.

Figure~\ref{fig:num-geometry-speed}(a) shows that, within the simulated
range of chain lengths, $n_{95}$ grows approximately linearly with the number of
system qubits $N_S$ for the perpendicular flyby, which addresses only
two sites per round, whereas it remains approximately constant for the
parallel flyby, which addresses every site in each round. Apart from the shortest chains, the parallel
flyby therefore converges faster, and its advantage increases with
system size. The relative late-time energy error remains at the percent
level for both geometries and does not grow with system size.

\subsection{Thermal observables on a two-dimensional lattice}
\label{subsec:num-2d}

\begin{figure}
    \centering
    \includegraphics[width=0.8\columnwidth]{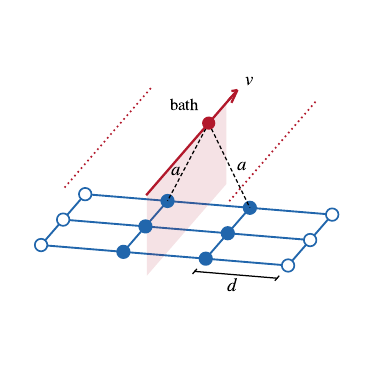}
    \caption{
        \textit{Flyby geometry on a two-dimensional square lattice.}
        The bath qubit (red) moves at constant speed $v$ parallel
        to the columns of a square lattice with spacing $d$, in
        the vertical plane (shaded) midway between two neighboring
        columns. The closest-approach distance to the sites of both
        columns (filled symbols) is $a$ (dashed lines). Dotted lines
        indicate the other possible trajectories. In each round,
        one trajectory is selected at random.
    }
    \label{fig:num-lattice-geometry}
\end{figure}

Having established detailed balance and the phase condition on
one-dimensional chains, we now combine both ingredients to prepare
thermal states of two-dimensional systems and test whether their
observables are reproduced. We consider square lattices of size
$2\times2$, $2\times3$, $3\times3$ and $4\times3$, with a flyby geometry
illustrated in Fig.~\ref{fig:num-lattice-geometry}. In each
round, one pair of neighboring columns is drawn at random, and one bath
qubit flies parallel to the columns in the vertical plane midway between
them. Its closest distance to the sites of both columns is $a$, and it
passes all rows of the lattice. The bath gap is fixed by the first
phase-matched point of Eq.~\eqref{eq:multisite-phase-condition-chain},
$hd/(\pi v)=1$, and the trajectory is optimized on
$\Omega_{\mathrm{rel}}$ with
$\theta=0.25$.

The dynamics is simulated with the quantum-trajectory approach, and each
run consists of 5000 rounds, averaged over 50 quantum trajectories.

\begin{figure*}[tb]
    \centering
    \includegraphics[width=\textwidth]{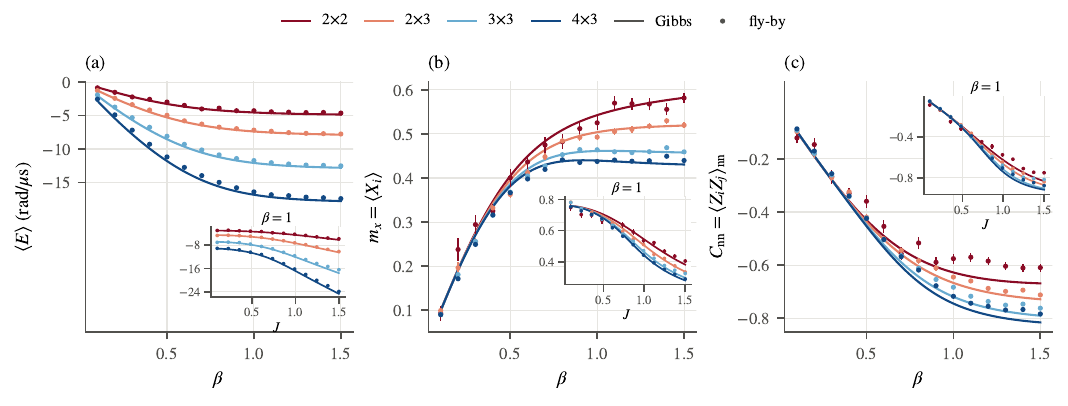}
    \caption{%
        \textit{Steady-state observables of the two-dimensional
        transverse-field Ising model.} Points show the flyby steady state,
        solid lines the Gibbs values from exact diagonalization, for
        lattices from $2\times2$ to $4\times3$ (colors).
        (a)~Energy $\langle H_S\rangle$, (b)~transverse magnetization $m_x$
        and (c)~nearest-neighbor correlator $C_{\mathrm{nn}}$ for
        $J=1\,\mathrm{rad}/\mu\mathrm{s}$ and varying $\beta$.
        \textit{Insets:} the same observables for $\beta=1$ and varying $J$.
        Error bars are due to finite sampling over quantum trajectories.%
    }
    \label{fig:num-gibbs-observables}
\end{figure*}

In Fig.~\ref{fig:num-gibbs-observables}, we show the expectation values of
three steady-state observables as a function of $\beta$ at fixed
$J=1\,\mathrm{rad}/\mu\mathrm{s}$ (main panels) and as a function of $J$ at
fixed $\beta=1$ (insets). In
each case, the points represent the last flyby state, while the
solid lines are the exact thermal values. In
Fig.~\ref{fig:num-gibbs-observables}(a), we show the energy
\begin{equation}
    E=\langle H_S\rangle.
    \label{eq:num-energy}
\end{equation}
The energy is diagonal in the eigenbasis of $H_S$ and probes only
the populations. We therefore also consider the transverse magnetization
(Fig.~\ref{fig:num-gibbs-observables}(b)),
\begin{equation}
    m_x=\frac{1}{N_S}\sum_{i=1}^{N_S}\langle X_i\rangle ,
    \label{eq:num-mx}
\end{equation}
which is sensitive to coherences in the computational basis, and the
nearest-neighbor correlator (Fig.~\ref{fig:num-gibbs-observables}(c)),
\begin{equation}
    C_{\mathrm{nn}}=\frac{1}{N_{\mathrm{bonds}}}\sum_{\langle ij\rangle}\langle Z_iZ_j\rangle ,
    \label{eq:num-cnn}
\end{equation}
which probes spatial correlations. Here $\langle ij\rangle$ runs over the
$N_{\mathrm{bonds}}$ nearest-neighbor pairs of the lattice, and each
expectation value is evaluated as in Eq.~\eqref{eq:num-trajectory-average}. For every parameter set, $\tau_\star$, $a$
and $v$ are re-optimized.

For all lattice sizes considered, the flyby protocol reproduces
the dependence of the three observables on both the inverse
temperature $\beta$ and the interaction strength $J$.
The energy and transverse magnetization are in good agreement
with their exact thermal values over the entire parameter range
studied. Larger deviations are observed for the nearest-neighbor
correlator at low temperatures and strong interactions, where
the protocol systematically underestimates the magnitude of the
antiferromagnetic correlations. These deviations are most
pronounced for the $2\times2$ lattice and tend to decrease
with increasing system size. Overall, these results suggest that
the flyby protocol can reliably reproduce thermal observables
on two-dimensional lattices.

\section{Toward Experimental Implementation}
\label{sec:experiment}

The simulations of Sec.~\ref{sec:numerics} assume an ideal realization of
the flyby protocol. In this section, we study how the steady state is
affected by the dominant error sources of current Rydberg-atom
processors. We first introduce the error model and then analyze how the
deviation from the Gibbs state depends on the error strength.

\subsection{Error model}
\label{subsec:exp-error-model}

We consider two types of errors that dominate in current Rydberg-atom
processors: incoherent noise on every qubit and disorder in the atomic
positions. The corresponding parameter values are representative of
current experimental platforms~\cite{Dalyac2026noise} and are listed
in Table~\ref{tab:exp-errors}.

\paragraph{Decay and dephasing.}
Each system and bath qubit is subject to decay from the Rydberg state
$\ket{r}$ to the ground state $\ket{g}$ and to dephasing, described by the
jump operators~\cite{Dalyac2026noise,deLeseleuc2018}
\begin{equation}
    L_{1}=\sqrt{\gamma_1}\,\ket{g}\!\bra{r},
    \qquad
    L_{2}=\sqrt{\gamma_2}\,\ket{r}\!\bra{r},
    \label{eq:exp-jump-operators}
\end{equation}
where $\gamma_1$ is the effective decay rate of the Rydberg state and
$\gamma_2$ the effective dephasing rate. The noise acts on both system and
bath qubits during the collisions, and on the system during the free
evolution. We include it by unraveling the dynamics into quantum
trajectories.

\paragraph{Position disorder.}
The finite temperature of the atoms leads to shot-to-shot fluctuations of
their positions~\cite{deLeseleuc2018,Dalyac2026noise}. At the beginning of each round, we displace every system
atom and the starting point of the bath trajectory by a random displacement vector. Its components are drawn from a normal distribution with
zero mean, with standard deviation $\sigma_{xy}$ in the lattice plane and
$\sigma_z$ perpendicular to it. The bath velocity is left unchanged. The
displacements stay fixed during the collision and the subsequent free
evolution, and are redrawn in the next round. The disorder therefore
changes both the couplings $J_{ij}$ of the system and the closest approach
of the bath qubit to each site. The target state $\rho_\beta$ is always
defined with the ideal positions.

\begin{table}[tb]
    \centering
    \begin{tabular}{llc}
        \hline\hline
        error & parameter & value \\
        \hline
        Rydberg decay & $\gamma_1$ & $0.01\,\mu\mathrm{s}^{-1}$ \\
        dephasing & $\gamma_2$ & $0.05\,\mu\mathrm{s}^{-1}$ \\
        in-plane position disorder & $\sigma_{xy}$ & $0.22\,\mu\mathrm{m}$ \\
        out-of-plane position disorder & $\sigma_{z}$ & $1\,\mu\mathrm{m}$ \\
        \hline\hline
    \end{tabular}
    \caption{
    \textit{Experimental noise parameters.}
    Representative values are taken from
    Ref.~\cite{Dalyac2026noise}. In the simulations,
    all values are multiplied by a common scale factor $f$.
    }
    \label{tab:exp-errors}
\end{table}

This model does not include other error sources, such as laser amplitude
and detuning noise or state preparation and measurement errors~\cite{deLeseleuc2018}.

\subsection{Noisy results}
\label{subsec:exp-results}

We simulate the perpendicular flyby on a chain of $N_S=4$ atoms at
$\beta=0.5$, with $\theta=0.2$ and $h=6\,\mathrm{rad}/\mu\mathrm{s}$, averaging over $500$ quantum trajectories of
$3000$ rounds each. As a figure of merit, we use the relative deviation
of the steady-state energy from its thermal value,
$\lvert\langle H_S\rangle-E_\beta\rvert/\lvert E_\beta\rvert$, where
$\langle H_S\rangle$ is averaged over the trajectories and the last
$100$ rounds. To identify which level of noise the protocol tolerates,
we multiply all noise parameters of Table~\ref{tab:exp-errors} by a
common scale factor $f$, so that $f=1$ corresponds to the current
hardware.

\begin{figure}[h]
    \centering
    \includegraphics[width=\columnwidth]{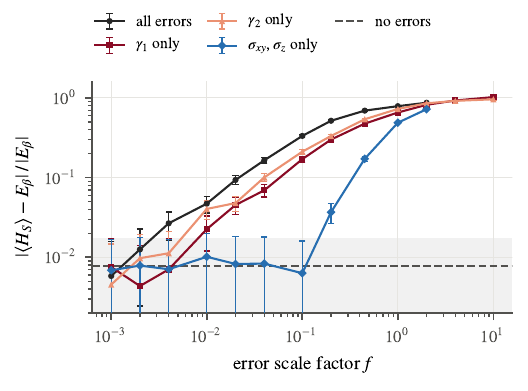}
    \caption{%
        \textit{Steady-state error versus error strength.} Relative
        deviation of the steady-state energy from the Gibbs energy as a
        function of the scale factor $f$ multiplying the noise parameters
        of Table~\ref{tab:exp-errors}, with all noise sources combined, only Rydberg decay
        $\gamma_1$, only dephasing $\gamma_2$, or only position disorder
        $\sigma_{xy},\sigma_z$ switched on. The dashed line and shaded band
        show the noiseless protocol and its statistical uncertainty. Error
        bars are due to finite sampling over quantum trajectories.%
    }
    \label{fig:exp-error-scale}
\end{figure}

Figure~\ref{fig:exp-error-scale} shows the steady-state error as a
function of the scale factor $f$, with all noise sources combined and
with each switched on separately. For $f\lesssim2\times10^{-3}$, the relative energy errors are indistinguishable from the noiseless result within statistical uncertainty. Beyond this point, the error grows steadily with $f$ under decay and
dephasing, with dephasing having a slightly larger effect. With all
noise sources switched on, the error roughly follows these two curves but is
always larger than either of them. Position disorder behaves differently. Its error remains
at the noiseless level up to $f\approx0.15$, corresponding to
$\sigma_{xy}\approx30\,\mathrm{nm}$ and $\sigma_z\approx0.15\,\mu\mathrm{m}$,
and then rises steeply. At the current hardware values, $f=1$, the
relative error reaches about $80\%$ with all noise sources, and for larger $f$
it approaches one. This limit corresponds to a vanishing energy,
$\langle H_S\rangle\to\Tr H_S/2^{N_S}=0$, i.e., the noise heats the
system toward infinite temperature. For the system and parameter values considered here, achieving
a relative energy error of about $5\%$ requires reducing Rydberg
decay and dephasing by roughly two orders of magnitude,
$f \approx 10^{-2}$, whereas position disorder only needs to be
reduced by about a factor of five, $f \approx 0.2$. A more detailed analysis of the interplay between flyby-induced
relaxation and noise, including the dependence on the protocol
parameters and the number of bath qubits, is provided in
Appendix~\ref{app:flyby-noise}.

\section{Discussion}
\label{sec:discussion}

The numerical results above show that straight flybys can prepare states
close to the target Gibbs state, with a temperature that is tunable through
the trajectory alone. Whether the protocol is
practical, however, depends on the resources it requires and on its
robustness. Because the protocol converges to a fixed point rather than
executing a circuit of fixed depth, its runtime is set by how quickly the
system approaches the stationary state, and its accuracy by how far that
state lies from $\rho_\beta$, both in the ideal protocol and under the
noise acting while the system evolves. These considerations determine its
prospects on current and near-term hardware.

\subsection{Runtime}
\label{subsec:disc-runtime}

The total runtime of the protocol is the number of rounds required to
reach a prescribed accuracy, multiplied by the duration of a single
round. We first relate the number of rounds to the spectrum of the
averaged round channel, then estimate the duration of a round, and
finally discuss how the accuracy of the stationary state trades off
against the speed of convergence.

\paragraph{Number of rounds.}
As described in Appendix~\ref{sec:app_derivation}, each round
acts on the system as a quantum channel $\Phi$,
Eq.~\eqref{eq:app-round-channel}. Assuming that $\Phi$ is
mixing and diagonalizable, the convergence rate toward its
unique stationary state $\rho_\infty$ is governed by the
spectral gap $\Delta=1-\abs{\lambda_2}$, where $\lambda_2$ is the
eigenvalue of second-largest modulus~\cite{Burgarth2013,Szehr2015}.
To reach a trace distance
$d_{\mathrm{tr}}(\rho_k,\rho_\infty)\leq\eta$, it suffices
to perform
\begin{equation}
    N_{\mathrm{rounds}}
    = \left\lceil \frac{1}{\Delta}
    \ln\frac{C}{\eta} \right\rceil
    \label{eq:n-rounds}
\end{equation}
rounds, where $C$ is a constant determined by the initial
state and the eigenoperators of $\Phi$.

The number of rounds thus depends only logarithmically on the target
precision, consistent with the exponential relaxation observed in
Fig.~\ref{fig:num-convergence}(c). The runtime is thus largely determined by the scaling of the
spectral gap $\Delta$ with the system size $N_S$, which depends
on both the system Hamiltonian and the dynamics of the protocol. In general, the mixing time can grow exponentially
with the system size. Slow mixing can arise, for instance,
in ordered phases at low temperatures, where local
dynamics must pass through configurations of low thermal
weight to transition between symmetry-broken
configurations~\cite{Gamarnik2024slow}. For other systems, the spectral gap need not decrease
exponentially with $N_S$, as demonstrated for a class of
quantum Gibbs samplers for the one-dimensional nearest-neighbor
transverse-field Ising chain~\cite{Bergamaschi2026}.
Polynomial-time convergence has also been established for a
related repeated-interaction Gibbs sampler for several classes
of noncommuting Hamiltonians, including one-dimensional spin
chains~\cite{Slezak2026}.
Whether similar bounds hold for the flyby protocol remains
an open question. Our numerical results in
Fig.~\ref{fig:num-geometry-speed} are consistent with
polynomial scaling. Over the range of system sizes studied,
the number of rounds grows approximately linearly with
$N_S$ when the bath qubit interacts with two sites per round
(perpendicular flyby) and remains approximately constant when
it interacts with all system qubits (parallel flyby).

\paragraph{Duration of a single round.}
A round consists of the flyby, of duration $T = t_f - t_0$, and the
free evolution for a random duration $s$ with mean $\bar{s}$, so that
$t_{\mathrm{round}} = T + \bar{s}$. Since the interaction decays only
algebraically with distance, the flyby has no sharp beginning or end. We therefore define $T$ as the time the bath atom spends on the part of
its trajectory where the interaction is nonnegligible. As a threshold, we
choose $10^{-3}$ of the maximum interaction strength. From
Eq.~\eqref{eq:flyby-interaction},
$f_{\mathrm{fb}}(t)/f_{\mathrm{fb}}(0) = (1 + t^2/\tau_\star^2)^{-3}$
depends only on $t/\tau_\star$. The interaction time is therefore set
by $\tau_\star$ alone and is independent of the integrated coupling strength $\theta$. Requiring the envelope to
have decayed to $10^{-3}$ of its maximum gives $\abs{t} \approx
3\tau_\star$ and hence $T \approx 6\tau_\star$. Numerically, we find that the characteristic interaction time
$\tau_\star$ increases with $\beta$. In the large-gap limit,
this dependence becomes linear, with $\tau_\star=\beta/4$
[Eq.~\eqref{eq:app_gap_limit}]. For the parameters of
Table~\ref{tab:num-flyby}, it ranges from $\tau_\star = 0.12\,\mu$s at
$\beta = 0.1$ to $0.48\,\mu$s at $\beta = 1$, giving
$T \approx 0.7$--$2.9\,\mu$s. For the parallel flyby, the
bath qubit additionally travels along the chain, adding $(N_S - 1)\,d/v$,
which equals $(N_S - 1)\,\pi/h$ at the first phase-matched point,
Eq.~\eqref{eq:multisite-phase-condition-chain}. For the parameters of
Fig.~\ref{fig:num-geometry-speed}, this amounts to
$\pi/h \approx 0.19\,\mu$s per site. Thus, even though the number of
rounds of the parallel flyby remains approximately constant, the total
runtime grows linearly with $N_S$ through the duration of each round.

\subsection{Accuracy versus speed}
\label{subsec:disc-accvsspeed}
The protocol converges to its stationary state $\rho_\infty$, which in
general differs from the Gibbs state $\rho_\beta$. Both this remaining
deviation $d_{\mathrm{tr}}(\rho_\infty, \rho_\beta)$ and the speed of
convergence are controlled by the parameters left free by the trajectory
optimization of Sec.~\ref{subsec:trajectory-optimization}: the bath gap
$h$, the integrated coupling strength $\theta$, and the upper transition bound
$\omega_{\max}$. The deviation has two origins, the weak-coupling
expansion and the detailed-balance mismatch of the flyby envelope, and
each can be reduced only at the price of slower convergence, as quantified
in Appendix~\ref{app:flyby_parameters}.

The first origin of the error is the weak-coupling expansion, controlled
by the integrated coupling strength. Detailed balance, Eq.~\eqref{eq:pulse_detailed_balance},
holds only for the leading-order transition probabilities, and higher
orders in the integrated coupling strength cause a deviation of order
$\mathcal{O}(\theta^2)$~\cite{REF_protocol}. The transition probabilities
themselves, however, also scale as $\theta^2$,
Eq.~\eqref{eq:transition_prob}, so that the number of rounds required for
convergence grows as $\theta^{-2}$. Reducing $\theta$ therefore improves
the accuracy at the cost of slower convergence. Both scalings are
confirmed numerically in Fig.~\ref{fig:app-range-theta}(b,c).

The second origin of the error is the detailed-balance mismatch of the
flyby envelope, measured by $\varepsilon$, the remaining value of the
objective in Eq.~\eqref{eq:tau-optimization}. It can be tuned by the bath
gap $h$. Numerically, we find that for a fixed optimization interval
$\Omega_{\mathrm{rel}}$, $\varepsilon$ decreases with increasing $h$, and
that lower temperatures require a larger $h$ to reach the same accuracy
[Fig.~\ref{fig:app-bath-gap}(a)]. Analytically, the mismatch vanishes in
the limit $h \to \infty$ with $\tau = \beta/4$,
Eq.~\eqref{eq:app_gap_limit}. For a sufficiently small integrated coupling strength,
the deviation of the stationary state from the Gibbs state closely
follows $\varepsilon$ [Fig.~\ref{fig:app-bath-gap}(a,b)].
A large bath gap, however, slows convergence by detuning the bath
from the system transitions. According to Eqs.~\eqref{eq:transition_prob}
and~\eqref{eq:flyby-fourier-normalized}, the downward transition
probabilities are proportional to
$P^2(\tau\abs{\omega-h})\,e^{-2\tau\abs{\omega-h}}$
and decay exponentially once $h$ exceeds the relevant transition
energies. Choosing
$h$ close to these energies, where downward transitions are resonant,
instead favors fast relaxation. Moreover, since the second-order
transitions are suppressed while higher-order contributions in $\theta$
are not suppressed in the same way, the latter can then dominate, and a
large gap therefore requires a smaller integrated coupling strength. As shown in Fig.~\ref{fig:app-bath-gap}(c), for larger $\theta$,
the deviation no longer follows $\varepsilon$. Instead, it is
largest at large $h$, where detailed balance is
most closely satisfied, and smallest at intermediate bath gaps. A larger bath gap thus slows convergence both directly and through
the smaller integrated coupling strength it requires.

The detailed-balance mismatch also depends on the upper transition bound
$\omega_{\max}$. Transitions above $\omega_{\max}$ are not constrained by
Eq.~\eqref{eq:tau-optimization} and can violate detailed balance strongly,
so $\Omega_{\mathrm{rel}}$ must cover all transitions that carry
appreciable weight. A broader interval, however, requires a larger bath
gap to maintain detailed-balance accuracy, which again slows relaxation. 

The interplay between the two errors
is shown in Fig.~\ref{fig:app-range-theta}(a,b): for a sufficiently broad
interval, the deviation scales as $\theta^2$, whereas for a narrow
interval the detailed-balance mismatch dominates at small $\theta$ and the
deviation saturates. 

For $J=g=1\,\mathrm{rad}/\mu\mathrm{s}$, we numerically find that
almost all of the transition weight lies within
$[0,6]\,\mathrm{rad}/\mu\mathrm{s}$ for both chains and
two-dimensional lattices, with little dependence on the system
size [Fig.~\ref{fig:app-wmax}]. This observation is consistent
with the local nature of the coupling
operators~\cite{Arad2016}.
This justifies the interval used in Sec.~\ref{sec:numerics}. Accordingly,
we set $h = \omega_{\max}$ for the perpendicular flyby and use the first
phase-matched point, Eq.~\eqref{eq:multisite-phase-condition-chain}, for
the parallel flyby to keep $h$ small. The integrated coupling strength is chosen case by
case.

Both errors of the ideal protocol can thus be reduced only at the price
of slower convergence. On hardware, noise adds a third contribution that
favors the opposite choice, namely fast relaxation through a larger
$\theta$ and shorter rounds. The parameters
must therefore be chosen jointly, balancing all three contributions rather
than minimizing any single one.

\subsection{Noise}
\label{subsec:disc-noise}

Because the protocol is dissipative, noise affects it differently than
it affects a gate-based circuit, where errors accumulate over the entire
computation. Here, the engineered dissipation drives the system toward
$\rho_\infty$ in every round, while the noise drives it away, and the
steady state is set by the balance between the two. This observation is consistent with general perturbation
bounds for quantum channels, which relate the sensitivity
of the stationary state to perturbations of the channel
to its mixing time~\cite{SzehrWolf2013}.
In the simulations of Fig.~\ref{fig:exp-error-scale}, reaching a relative
energy error of a few percent requires reducing decay and dephasing by
about two orders of magnitude and position disorder by about a factor
of five. The competition between noise and flyby-induced relaxation
also affects the choice of the protocol parameters, as discussed
in Appendix~\ref{app:flyby-noise}. At small $\theta$, relaxation
is too slow to counteract the effects of noise, whereas at
large $\theta$, finite-coupling corrections limit the accuracy
of the protocol. The steady-state error is therefore minimized
at an intermediate coupling strength. The error is generally
smaller at higher temperatures, where the target Gibbs state
is closer to the maximally mixed state
[Fig.~\ref{fig:noise-theta-beta}]. Another way to enhance
relaxation is to increase the number of bath qubits per round,
which can both accelerate convergence and reduce the steady-state
error in the presence of noise
[Fig.~\ref{fig:noise-bath-energy}]. These results suggest that
optimizing the coupling strength and employing multiple bath
qubits may relax the experimental requirements on noise levels.

\section{Conclusion}
\label{sec:disc-conclusion}

We have proposed a protocol for preparing Gibbs states on Rydberg-atom
arrays, in which the system is thermalized by bath atoms that fly past
it along straight trajectories. The protocol requires bath atoms that are
launched with controlled velocity, a fresh bath atom in every round, and
local addressing of the bath atoms with a constant transverse drive that
sets the bath gap. The system--bath coupling is provided by the native
Rydberg interaction combined with a local detuning
(Appendix~\ref{app:app_rydberg}). The protocol is a natural fit for the Rydberg architecture because
the distance dependence of the van der Waals interaction lets the
trajectory itself determine the coupling envelope, so that detailed
balance is engineered through geometry alone, without gates,
mid-circuit measurements or reset of the bath qubits. Numerically, we have shown for transverse-field Ising models
in one and two dimensions that optimized flybys prepare
states close to the target Gibbs state over a range of
temperatures and that multi-site flybys approximately satisfy
detailed balance at the predicted phase-matched points.
These results provide numerical support for both the trajectory
optimization procedure and the analytically derived phase condition. On
one-dimensional chains, phase-matched parallel flybys require an
approximately size-independent number of rounds over the chain lengths
studied, whereas the number of rounds of perpendicular flybys grows
linearly. On two-dimensional lattices, the steady state accurately
reproduces thermal observables such as the energy, transverse
magnetization, and nearest-neighbor correlations.

The main challenge for an experimental realization is noise. Current error rates remain too high for accurate state preparation,
and substantial reductions in Rydberg decay and dephasing are
required. A more fundamental question concerns the mixing time. Given the computational hardness of general ground-state
problems~\cite{Barahona1982,Kempe2006}, efficient
preparation of Gibbs states for arbitrary local
Hamiltonians is not expected at sufficiently low
temperatures. Efficient Gibbs-state preparation may nevertheless be
possible for particular classes of Hamiltonians.
Establishing such guarantees requires a more detailed
understanding of how the mixing time depends on the
properties of the underlying Hamiltonian, a challenge
also encountered in classical Monte Carlo
methods~\cite{LevinPeres2017,REF_protocol}.

Several extensions could improve the protocol. Truncating the interaction by cutting off the tails of the flyby
envelope would shorten each round and could reduce the
detailed-balance mismatch at the same time. How such a
truncation can be realized physically remains to be worked out. Allowing multiple independent bath qubits to pass simultaneously
in a single round preserves the underlying principle of the
protocol and is expected to accelerate convergence by driving
transitions at several sites in parallel. Numerical evidence
for this improvement in the presence of noise is provided
in Appendix~\ref{app:flyby-noise}. Interacting bath
qubits, such as several bath atoms passing the system together, would in
addition offer more freedom in shaping the effective coupling. Finally, a
time-dependent bath gap $h(t)$,
as explored in related cooling protocols~\cite{Mo2026}, during the flyby could provide two
benefits. It adds a control parameter beyond the trajectory, which can be
used to shape the filter function and satisfy the detailed-balance
condition more closely over a wider energy window. In addition,
sweeping the bath gap through a range of values during each round
brings the bath successively into resonance with different system
transitions, potentially accelerating convergence.

\begin{acknowledgments}
We thank Guillaume Villaret for valuable insights into the experimental hardware.
Claude Opus 5.5 and Claude Fable 5.2 (Anthropic) were used, under the direction of the authors, during the preparation of this manuscript to assist with copyediting, text polishing and proofreading, and with portions of the analytical derivations and calculations presented in this work. All AI-assisted derivations and calculations were independently verified by the authors; all scientific claims, conclusions, and content of this manuscript remain the sole responsibility of the authors.
\end{acknowledgments}


\bibliography{references}
\bibliographystyle{apsrev4-1}

\clearpage
\appendix

\section{Multi-site flyby derivation}
\label{sec:app_derivation}

\subsection{System--bath interaction and one-round channel}

We describe the repeated interactions between the system
and the bath qubits within the framework of collision
models~\cite{Ciccarello2022}. Consider a system of \(N_S\) qubits with Hamiltonian \(H_S\).
In each round, a single bath qubit passes the system and can
interact with several sites along its trajectory. In units where
\(\hbar=1\), the joint Hamiltonian is
\begin{align}
    H_{\mathrm{tot}}(t)
    &= H_0 + V(t), \\
    H_0
    &= H_S \otimes I_B + I_S \otimes H_B, \\
    V(t)
    &= \sum_{i=1}^{N_S}
        f_i(t)\, A_{S,i} \otimes B_B.
    \label{eq:app-general-interaction}
\end{align}
Here \(A_{S,i}\) and \(B_B\) are Hermitian operators acting on
system site \(i\) and the bath qubit, respectively. The real
coupling envelope \(f_i(t)\) describes the interaction with
site \(i\). As in Sec.~\ref{sec:flyby}, its time integral sets
the integrated coupling strength,
\[
    \int_{-\infty}^{\infty} \mathrm{d}t\, f_i(t) = \theta.
\]
The bath Hamiltonian and reset state are
\begin{equation}
    \begin{gathered}
    H_B=\frac{h}{2}X_B,
    \qquad
    \phi_B=\ket{g}\!\bra{g},
    \\
    \ket{g}=\ket{-},
    \qquad
    \ket{e}=\ket{+},
    \end{gathered}
\end{equation}
where $h>0$ is the bath excitation gap. At the beginning of
each round, the joint state is \(\rho\otimes\phi_B\), where
\(\rho\) is the current system state.

Let \(t_0\) and \(t_f\) denote the beginning and end of the
collision, and let \(T=t_f-t_0\). The joint propagator is
\begin{equation}
    U(t_f,t_0)
    = \mathcal T\exp\!\left[
        -i\int_{t_0}^{t_f}\mathrm{d}t\,H_{\mathrm{tot}}(t)
      \right].
\end{equation}
After the collision, the bath qubit is discarded. Taking the
partial trace in its energy basis gives the collision channel
\begin{align}
    \mathcal E(\rho)
    &= \operatorname{Tr}_B\!\left[
        U(t_f,t_0)(\rho\otimes\phi_B)U^\dagger(t_f,t_0)
      \right] \nonumber\\
    &= \sum_{r\in\{g,e\}} M_r\rho M_r^\dagger,
    \nonumber\\
    M_r
    &= \bra{r}U(t_f,t_0)\ket{g}.
    \label{eq:app-collision-channel}
\end{align}
The bath matrix elements \(M_r\) are operators on the system.
Including the subsequent free evolution for a random duration
\(s\), the averaged one-round channel is
\begin{equation}
    \Phi(\rho)
    = \mathbb E_s\!\left[
        e^{-iH_Ss}\,\mathcal E(\rho)\,e^{iH_Ss}
      \right].
    \label{eq:app-round-channel}
\end{equation}

\subsection{Interaction picture}

Define the free and interaction-picture propagators by
\begin{align}
    U_0(t,t_0) &= e^{-iH_0(t-t_0)}, \\
    Q_I(t,t_0) &= U_0^\dagger(t,t_0)\,U(t,t_0).
\end{align}
Since the system and bath terms in \(H_0\) commute, the
interaction-picture coupling operators are
\begin{align}
    A_{S,i}(t)
    &= e^{iH_S(t-t_0)}A_{S,i}e^{-iH_S(t-t_0)}, \\
    B_B(t)
    &= e^{iH_B(t-t_0)}B_Be^{-iH_B(t-t_0)}.
\end{align}
Differentiating \(Q_I(t,t_0)\) gives the equation of motion,
and evaluating its definition at \(t=t_0\) gives the initial condition,
\begin{align}
    i\partial_t Q_I(t,t_0) &= V_I(t)Q_I(t,t_0),
    & Q_I(t_0,t_0) &= I.
\end{align}
The interaction-picture Hamiltonian is
\begin{equation}
    V_I(t)
    = \sum_{i=1}^{N_S} f_i(t)\,A_{S,i}(t)\otimes B_B(t).
\end{equation}
The propagator at the end of the collision is therefore
\begin{equation}
    Q_I(t_f,t_0)
    = \mathcal T\exp\!\left[
        -i\int_{t_0}^{t_f}\mathrm{d}t\,V_I(t)
      \right].
\end{equation}
Writing \(Q_I=Q_I(t_f,t_0)\), the collision channels in the two
pictures satisfy
\begin{align}
    \mathcal E_I(\rho)
    &= \operatorname{Tr}_B\!\left[
        Q_I(\rho\otimes\phi_B)Q_I^\dagger
      \right], \\
    \mathcal E(\rho)
    &= e^{-iH_ST}\,\mathcal E_I(\rho)\,e^{iH_ST}.
    \label{eq:app-channel-pictures}
\end{align}
The free bath propagator drops out under the partial trace.

\subsection{Dyson expansion and Lindblad form}

Following the perturbative approach of
Ref.~\cite{REF_protocol}, we expand the interaction-picture
propagator to second order in $\theta$.
Introduce the first two Dyson integrals
\begin{align}
    K &= \int_{t_0}^{t_f}\mathrm{d}t\,V_I(t), \\
    D &= \int_{t_0}^{t_f}\mathrm{d}t
         \int_{t_0}^{t}\mathrm{d}t'\,V_I(t)V_I(t').
\end{align}
Since \(K=\mathcal O(\theta)\) and \(D=\mathcal O(\theta^2)\),
the interaction-picture propagator is
\begin{equation}
    Q_I = I-iK-D+\mathcal O(\theta^3).
\end{equation}
Setting \(R=\rho\otimes\phi_B\) and substituting into the reduced
channel gives
\begin{align}
    \mathcal E_I(\rho)
    &= \rho-i[K_g,\rho]
       \nonumber\\
    &\quad
       +\operatorname{Tr}_B\!\left[
          KRK-DR-RD^\dagger
        \right]
       +\mathcal O(\theta^3), \\
    K_g
    &= \bra{g}K\ket{g}
       \nonumber\\
    &= \sum_i\int_{t_0}^{t_f}\mathrm{d}t\,
       f_i(t)\,\bra{g}B_B(t)\ket{g}\,A_{S,i}(t).
\end{align}
The first-order term vanishes for every system state precisely
when \(K_g\) is proportional to \(I_S\). For the flyby, the
stronger condition
\begin{equation}
    \bra{g}B_B(t)\ket{g}=0
    \qquad \text{for all }t
    \label{eq:app-centering}
\end{equation}
holds. Indeed, \(\ket{g}\) is an eigenstate of \(H_B\), so that
\(\bra{g}B_B(t)\ket{g}=\bra{g}B_B\ket{g}\). For \(B_B=Z_B\),
this expectation value is \(\bra{-}Z_B\ket{-}=0\).

Under Eq.~\eqref{eq:app-centering}, the leading correction is
second order and can be written explicitly as
\begin{align}
    \mathcal E_I(\rho)
    &= \rho+\mathcal L(\rho)+\mathcal O(\theta^3), \\
    \mathcal L(\rho)
    &= -\int_{t_0}^{t_f}\mathrm{d}t
         \int_{t_0}^{t}\mathrm{d}t'\,
       \nonumber\\
    &\qquad\times
         \operatorname{Tr}_B\!\left(
           [V_I(t),[V_I(t'),\rho\otimes\phi_B]]
         \right).
    \label{eq:app-dyson-second-order}
\end{align}
For a single bath qubit initialized in \(\ket{g}\), the centering
condition gives \(\bra{g}K\ket{g}=0\). The only remaining
first-order bath amplitude ends in \(\ket{e}\), so a single jump
operator suffices:
\begin{align}
    L
    &= \bra{e}K\ket{g} \nonumber\\
    &= \sum_i\int_{t_0}^{t_f}\mathrm{d}t\,
       f_i(t)\,\bra{e}B_B(t)\ket{g}\,A_{S,i}(t).
    \label{eq:app-jump-operator}
\end{align}
With the Lamb-shift operator
\begin{equation}
    H_{\mathrm{LS}}
    = \frac{1}{2i}\bra{g}(D-D^\dagger)\ket{g},
\end{equation}
the second-order correction in Eq.~\eqref{eq:app-dyson-second-order}
takes the Lindblad form~\cite{Gorini1976,Lindblad1976}
\begin{equation}
    \mathcal L(\rho)
    = -i[H_{\mathrm{LS}},\rho]
      +L\rho L^\dagger
      -\frac12\{L^\dagger L,\rho\}.
    \label{eq:app-lindblad-form}
\end{equation}
Here \(\mathcal L\) describes the order-\(\theta^2\) change
accumulated during one collision.

\subsection{Transition probabilities in the energy basis}

Let \(H_S\ket{\phi_a}=E_a\ket{\phi_a}\) and
\(\Pi_a=\ket{\phi_a}\!\bra{\phi_a}\). For \(a\neq b\), the
second-order transition weight per round is
\begin{equation}
    W_{a\leftarrow b}
    = \bra{\phi_a}\mathcal L(\Pi_b)\ket{\phi_a}.
    \label{eq:app-transition-definition}
\end{equation}
Since \(\Pi_b\ket{\phi_a}=0\) and \(\bra{\phi_a}\Pi_b=0\),
the Lamb-shift commutator and both terms of the anticommutator
in Eq.~\eqref{eq:app-lindblad-form} have zero \(aa\) matrix
element. The jump term gives
\begin{align}
    W_{a\leftarrow b}
    &= \bra{\phi_a}L\Pi_bL^\dagger\ket{\phi_a} \nonumber\\
    &= \left|\bra{\phi_a}L\ket{\phi_b}\right|^2.
    \label{eq:app-transition-squared}
\end{align}
Because free evolution under \(H_S\) preserves energy populations,
the full one-round transition probability is
\begin{align}
    P_{a\leftarrow b}
    &= \bra{\phi_a}\Phi(\Pi_b)\ket{\phi_a}
       \nonumber\\
    &= W_{a\leftarrow b}+\mathcal O(\theta^4).
    \label{eq:app-transition-probability}
\end{align}

\subsection{Forward and reverse transitions for a multi-site flyby}

We now specialize to a trajectory along which the bath qubit
passes several system sites at the same closest-approach distance.
With the time-offset convention of the main text,
\begin{equation}
    V(t)
    = \sum_i f_{\mathrm{fb}}(t+\delta_i)\,
             Z_{S,i}\otimes Z_B,
\end{equation}
where the coupling envelope at site $i$ is centered at
$t=-\delta_i$.
Since $Z_B\ket{g}=\ket{e}$ and the bath excitation gap is $h$,
\begin{equation}
    \bra{e}Z_B(t)\ket{g}=e^{ih(t-t_0)}.
\end{equation}
Consider two system energy eigenstates with $E_b>E_a$
and define
\begin{equation}
    \omega=E_b-E_a>0,
    \qquad
    z_i=\bra{\phi_a}Z_{S,i}\ket{\phi_b}.
\end{equation}
For the downward transition $b\to a$, the corresponding
system matrix element is
\begin{equation}
    \bra{\phi_a}Z_{S,i}(t)\ket{\phi_b}
    =e^{-i\omega(t-t_0)}z_i.
\end{equation}
Inserting both matrix elements into
Eq.~\eqref{eq:app-jump-operator} gives
\begin{align}
    \bra{\phi_a}L\ket{\phi_b}
    &= \sum_i z_i\int_{t_0}^{t_f}\mathrm{d}t\,
      f_{\mathrm{fb}}(t+\delta_i)
      \nonumber\\
    &\qquad\times
      e^{i(h-\omega)(t-t_0)}.
    \label{eq:app-transition-amplitude}
\end{align}
The factor $e^{-i(h-\omega)t_0}$ is common to all sites
and drops out of the squared modulus. In the limit of an
infinite interaction window, we extend the integration
over each envelope to the real line. Changing variables
to $u=t+\delta_i$ and using the shifted Fourier transform
defined in Eq.~\eqref{eq:fbar} gives
\begin{align}
    &\int_{-\infty}^{\infty}\mathrm{d}t\,
    f_{\mathrm{fb}}(t+\delta_i)e^{i(h-\omega)t}
    \nonumber\\
    &\qquad= e^{-i(h-\omega)\delta_i}
       \bar f_h(\omega).
    \label{eq:app-shifted-site-pulse}
\end{align}
Thus each site contributes the same spectral factor and
a phase determined by its time offset. All site amplitudes
enter the same jump operator because they leave the bath
qubit in the same state $\ket{e}$.

Combining Eqs.~\eqref{eq:app-transition-squared},
\eqref{eq:app-transition-probability}
and~\eqref{eq:app-shifted-site-pulse}, we obtain the
downward transition probability
\begin{align}
    P_{a\leftarrow b}
    &= |\bar f_h(\omega)|^2
      \left|\sum_i e^{-i(h-\omega)\delta_i}z_i\right|^2
      \nonumber\\
    &\quad +\mathcal O(\theta^4).
    \label{eq:app-multisite-down}
\end{align}
For the upward transition $a\to b$, the sign of the
energy change is reversed, and Hermiticity gives
$\bra{\phi_b}Z_{S,i}\ket{\phi_a}=z_i^*$.
The corresponding transition probability is therefore
\begin{align}
    P_{b\leftarrow a}
    &= |\bar f_h(-\omega)|^2
       \left|\sum_i e^{-i(h+\omega)\delta_i}z_i^*\right|^2
       \nonumber\\
    &\quad +\mathcal O(\theta^4) \nonumber\\
    &= |\bar f_h(-\omega)|^2
       \left|\sum_i e^{+i(h+\omega)\delta_i}z_i\right|^2
       \nonumber\\
    &\quad +\mathcal O(\theta^4).
    \label{eq:app-multisite-up}
\end{align}
The last equality follows by complex conjugating the
entire sum inside the modulus. These expressions reproduce
the forward and reverse transition probabilities of the
main text for arbitrary complex matrix elements $z_i$.

\subsection{Cancellation of the interference factors in the transition ratio}
\label{app:multisite-phase-condition}

Denote the site sums in Eqs.~\eqref{eq:app-multisite-down}
and~\eqref{eq:app-multisite-up} by
\begin{align}
    S_{\downarrow}(\omega)
    &= \sum_i e^{-i(h-\omega)\delta_i}z_i, \\
    S_{\uparrow}(\omega)
    &= \sum_i e^{+i(h+\omega)\delta_i}z_i.
\end{align}
At each site, the two phase factors differ by a factor
independent of the transition energy,
\begin{equation}
    e^{+i(h+\omega)\delta_i}
    = e^{2ih\delta_i}\,e^{-i(h-\omega)\delta_i}.
\end{equation}
Suppose the time offsets satisfy the phase condition
\begin{equation}
    h(\delta_i-\delta_j)\in\pi\mathbb{Z}
    \label{eq:app-multisite-phase-condition}
\end{equation}
for all pairs of interacting sites $i$ and $j$.

Then \(e^{2ih(\delta_i-\delta_j)}=1\). Fixing any reference
site \(j\), we therefore have \(e^{2ih\delta_i}=e^{2ih\delta_j}\)
at every site. This common phase factors out of the upward sum,
\begin{align}
    S_{\uparrow}(\omega)
    &= \sum_i e^{2ih\delta_i}\,e^{-i(h-\omega)\delta_i}z_i
       \nonumber\\
    &= e^{2ih\delta_j}S_{\downarrow}(\omega).
\end{align}
Taking the squared modulus gives
\begin{equation}
    |S_{\uparrow}(\omega)|^2=|S_{\downarrow}(\omega)|^2
    \label{eq:app-equal-interference-factors}
\end{equation}
for arbitrary complex matrix elements \(z_i\).

Consequently, whenever both transition weights are nonzero, the common
interference factor cancels in the ratio of the second-order
transition weights,
\begin{align}
    \frac{W_{a\leftarrow b}}{W_{b\leftarrow a}}
    &=
    \frac{|\bar f_h(\omega)|^2\,|S_{\downarrow}(\omega)|^2}
         {|\bar f_h(-\omega)|^2\,|S_{\uparrow}(\omega)|^2}
    \nonumber\\
    &=
    \frac{|\bar f_h(\omega)|^2}{|\bar f_h(-\omega)|^2}
    = D_{\tau,h}(\omega).
    \label{eq:app-multisite-ratio}
\end{align}
Thus the multi-site trajectory preserves the single-site
detailed-balance ratio to leading order. Interference still
affects the magnitude of each transition weight. If the site sum
vanishes, both weights vanish and the ratio is undefined.

For a bath qubit moving at speed \(v\) parallel to a chain of
lattice spacing \(d\), adjacent time offsets differ in magnitude
by \(d/v\). All pairwise differences are integer multiples of
this interval, so Eq.~\eqref{eq:app-multisite-phase-condition}
reduces to
\begin{equation}
    \frac{hd}{v}\in\pi\mathbb Z.
\end{equation}

\section{Implementation with the native Rydberg Hamiltonian}
\label{app:app_rydberg}

The native interaction between a moving bath atom and the system
atoms is
\begin{equation}
    V_{nn}(t)
    = \sum_i U_i(t)\,n_{S,i}\otimes n_B,
    \qquad
    U_i(t)=\frac{C_6^{\mathrm{Ryd}}}{r_{iB}(t)^6},
    \label{eq:app-native-nn}
\end{equation}
where \(r_{iB}(t)\) is the distance from the bath atom to site \(i\)
and \(n=(I+Z)/2\). Since the bath reset state \(\ket{g}=\ket{-}\)
is an eigenstate of \(H_B=(h/2)X_B\), the interaction-picture
expectations of \(n_B\) and \(Z_B\) are time independent,
\begin{equation}
    \bra{g}n_B(t)\ket{g}=\frac12,
    \qquad
    \bra{g}Z_B(t)\ket{g}=0.
\end{equation}
Thus the native \(nn\) interaction fails the centering condition
in Eq.~\eqref{eq:app-centering}. It therefore gives rise to a generally nonvanishing first-order
coherent correction to the collision channel. In contrast,
an \(n_{S,i}\otimes Z_B\) interaction satisfies
Eq.~\eqref{eq:app-centering} and couples the bath states through
\(\bra{e}Z_B\ket{g}=1\).

To isolate the desired \(n_{S,i}\otimes Z_B\) coupling, we substitute
\(n_B=(I_B+Z_B)/2\) into Eq.~\eqref{eq:app-native-nn}, leaving
the system occupation operator \(n_{S,i}\) unexpanded. This gives
\begin{equation}
    V_{nn}(t)
    = \sum_i \frac{U_i(t)}{2}\,n_{S,i}\otimes I_B
    + \sum_i \frac{U_i(t)}{2}\,n_{S,i}\otimes Z_B.
\end{equation}
The second term gives the desired coupling. The first term shifts
the energy of the occupied state at site \(i\) by \(U_i(t)/2\),
independently of the bath state. Since the native detuning enters
the Hamiltonian as \(-\Delta_i(t)n_{S,i}\), we cancel this shift
by increasing the detuning used to implement \(H_S\) by
\begin{equation}
    \Delta_i^{\mathrm{comp}}(t)
    = \frac{U_i(t)}{2}
    = \frac{C_6^{\mathrm{Ryd}}}{2r_{iB}(t)^6}.
    \label{eq:app-nz-detuning}
\end{equation}
Including this additional detuning leaves the effective flyby
interaction
\begin{align}
    V_{\mathrm{eff}}(t)
    &= V_{nn}(t)
       - \sum_i \Delta_i^{\mathrm{comp}}(t)\,n_{S,i}\otimes I_B
       \nonumber\\
    &= \sum_i \frac{U_i(t)}{2}\,n_{S,i}\otimes Z_B.
    \label{eq:app-effective-nz}
\end{align}
This compensation requires local detuning control only on the
stationary system qubits. Site-dependent detunings have been
realized experimentally in Rydberg-atom arrays using local
light shifts~\cite{Omran2019}.

\section{Choice of parameters}
\label{app:flyby_parameters}

The trajectory optimization in Sec.~\ref{subsec:trajectory-optimization} leaves three parameters to
choose: the bath gap $h$, the integrated coupling strength $\theta$,
and the upper frequency $\omega_{\max}$ of the optimization interval.
We first examine how the bath gap controls the accuracy of detailed
balance and the strength of the resulting transitions. We then examine how the integrated coupling strength $\theta$ and
the upper frequency $\omega_{\max}$ affect the stationary-state
error and the relaxation time, and identify when the weak-coupling
error or the detailed-balance mismatch dominates the deviation
from the Gibbs state. Finally, we determine how large the upper frequency $\omega_{\max}$
must be for the chains and lattices studied in Sec.~\ref{sec:numerics}.

\subsection{Bath gap}
\label{app:flyby_gap}

To examine the large-gap limit, fix a finite interval
$\Omega_{\mathrm{rel}}=[0,\omega_{\max}]$. For $h>\omega_{\max}$,
the downward-to-upward transition ratio of Eq.~\eqref{eq:flyby-detailed-balance} takes the form
\begin{equation}
 D_{\tau,h}(\omega)
 = e^{4\tau\omega}
   \left[
   \frac{P\bigl(\tau(h-\omega)\bigr)}
        {P\bigl(\tau(h+\omega)\bigr)}
   \right]^2 ,
 \label{eq:app_gap_ratio}
\end{equation}
where $P(x)=1+x+x^2/3$. For fixed $\tau>0$, the quadratic term in $P(x)$ dominates as
$h\to\infty$. Since $\omega$ remains bounded on $\Omega_{\mathrm{rel}}$,
the ratio of the two polynomials tends uniformly to one. Hence
$D_{\tau,h}(\omega)$ converges to $e^{4\tau\omega}$ uniformly on
this interval.

For $\beta>0$, choosing $\tau=\beta/4$ gives the target ratio
$e^{\beta\omega}$ in the large-gap limit. The optimized detailed-balance
error defined by Eq.~\eqref{eq:tau-optimization} therefore vanishes
on every fixed finite interval $\Omega_{\mathrm{rel}}$:
\begin{equation}
 0 \leq \varepsilon
 \leq \sup_{\omega\in\Omega_{\mathrm{rel}}}
      \left|\log D_{\beta/4,h}(\omega)-\beta\omega\right|
 \xrightarrow[h\to\infty]{} 0 .
 \label{eq:app_gap_limit}
\end{equation}

But the same limit suppresses the transitions themselves as well. For $h>\omega_{\max}$, the leading-order downward transition
probability in Eq.~\eqref{eq:transition_prob} contains the factor
\[
    |\bar f_h(\omega)|^2
    = \theta^2 P^2\bigl(\tau(h-\omega)\bigr)
      e^{-2\tau(h-\omega)},
\]
as follows from Eq.~\eqref{eq:flyby-fourier-normalized}. At fixed $\tau$ and $\theta$, this factor tends to
zero exponentially in $h$, up to the polynomial prefactor. The
upward transition is suppressed as well. Thus, for $\tau=\beta/4$, increasing $h$ brings the transition ratio
closer to its detailed-balance target at the cost of slower relaxation,
as both transition probabilities vanish in the large-gap limit.

\begin{figure*}[!htbp]
\centering
\includegraphics[width=\textwidth]{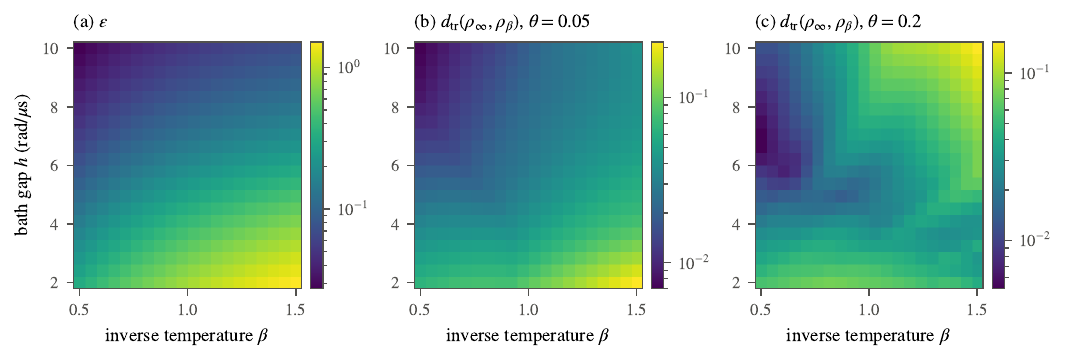}
\caption{\textit{Dependence on bath gap and inverse temperature.}
    Results as a function of the bath gap $h$ and inverse
    temperature $\beta$ for
    $\Omega_{\mathrm{rel}}=[0,6]\,\mathrm{rad}/\mu\mathrm{s}$.
    (a)~Optimized logarithmic detailed-balance mismatch
    $\varepsilon$ of Eq.~\eqref{eq:tau-optimization}.
    (b,c)~Trace distance $d_{\mathrm{tr}}(\rho_\infty,\rho_\beta)$
    for the four-site chain with perpendicular flybys at the
    coupling strengths indicated in the panels.
    All color scales are logarithmic.}
\label{fig:app-bath-gap}
\end{figure*}

We now investigate these analytical predictions numerically.
Figure~\ref{fig:app-bath-gap}(a) shows the optimized mismatch
for finite bath gaps on
$\Omega_{\mathrm{rel}}=[0,6]\,\mathrm{rad}/\mu\mathrm{s}$.
At fixed $\beta$, the mismatch decreases as $h$ increases,
in agreement with the analytical prediction.
Conversely, at fixed $h$, the mismatch increases with
increasing inverse temperature $\beta$.

To determine how this mismatch affects the prepared state, we use
the four-site chain of Sec.~\ref{subsec:num-perpendicular}. In each round, one bath qubit
crosses the chain perpendicularly through the midpoint of a randomly
chosen nearest-neighbor bond. In 	Sec.~\ref{sec:numerics}, the state is propagated
round by round for sampled realizations of the protocol. Here we construct the averaged one-round channel explicitly. Let
$\mathcal E_j$ denote the collision channel of
Eq.~\eqref{eq:app-collision-channel} for a flyby passing midway
between sites $j$ and $j+1$. We average over the choice of $j$
and the subsequent free-evolution time $s$,
\[
 \Phi(X)=\mathbb E_{j,s}\!\left[
   e^{-iH_Ss}\,\mathcal E_j(X)\,e^{iH_Ss}
 \right],
 \qquad \bar s=1\,\mu\mathrm{s}.
\]
We obtain the stationary state $\rho_\infty$ directly as the
unit-trace fixed point of $\Phi$ and compute its trace distance
$d_{\mathrm{tr}}(\rho_\infty,\rho_\beta)$ from the Gibbs state.

At $\theta=0.05$, the trace distance in
Fig.~\ref{fig:app-bath-gap}(b) closely follows the trend of the
detailed-balance mismatch in panel~(a). At the larger coupling in
panel~(c), the smallest trace distances occur at intermediate gaps.
For large $h$, the suppression of the leading transition
probabilities allows higher-order contributions in $\theta$ to
dominate the stationary-state error. This effect is most pronounced
at large $\beta$. In the perpendicular-flyby simulations, choosing
$h$ close to $\omega_{\max}$ gave a practical balance between
detailed-balance accuracy and relaxation speed.

\subsection{Integrated coupling strength and transition interval}
\label{app:flyby_range}

\begin{figure}[H]
\centering
\includegraphics[width=0.84\columnwidth]{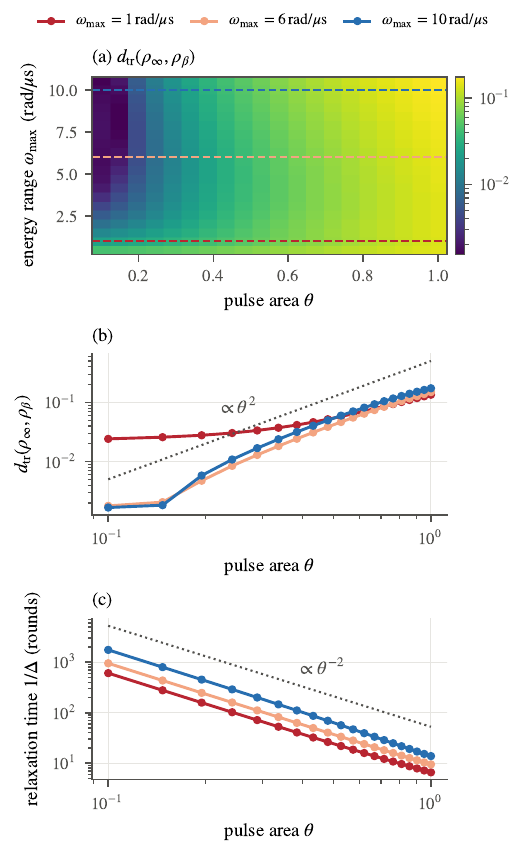}
\caption{
    \textit{Dependence on integrated coupling strength and upper
    transition frequency.}
    Results as a function of $\theta$ and $\omega_{\max}$ for
    the four-site chain at $\beta=0.25$ and $h=\omega_{\max}$.
    (a)~Fixed-point trace distance
    $d_{\mathrm{tr}}(\rho_\infty,\rho_\beta)$.
    Dashed lines mark $\omega_{\max}=1,6,10\,\mathrm{rad}/\mu\mathrm{s}$.
    (b)~Trace distance and (c)~inverse spectral gap along the same cuts.
    Dotted lines indicate the reference scalings $\theta^2$ and
    $\theta^{-2}$, respectively.
}
\label{fig:app-range-theta}
\end{figure}

The integrated coupling strength $\theta$ determines how accurately
the leading-order transition probabilities describe a flyby, while
$\omega_{\max}$ sets the highest frequency included in the
detailed-balance fit.
Figure~\ref{fig:app-range-theta} varies these two parameters for the
same four-site chain at $\beta=0.25$. For each interval
$[0,\omega_{\max}]$, we set $h=\omega_{\max}$ and optimize
$\tau_\star$ according to Eq.~\eqref{eq:tau-optimization}.

The cuts in Fig.~\ref{fig:app-range-theta}(a,b) distinguish the two
contributions to the stationary-state error. For
$\omega_{\max}=6$ and $10\,\mathrm{rad}/\mu\mathrm{s}$, the interval
covers the transitions carrying appreciable weight. Over the range shown, higher-order corrections dominate the
stationary-state error, and the trace distance decreases approximately
as $\theta^2$, consistent with the weak-coupling analysis of~\cite{REF_protocol}. For
$\omega_{\max}=1\,\mathrm{rad}/\mu\mathrm{s}$, appreciable
transitions lie outside the interval on which detailed balance is
optimized. Since $\theta$ cancels from the leading transition ratio,
reducing it cannot correct this mismatch. The trace distance
therefore approaches a plateau at small $\theta$.

To quantify the corresponding relaxation time, we compute the
eigenvalue $\lambda_2$ of second-largest modulus of the same
averaged channel $\Phi$. Its spectral gap is
$\Delta=1-|\lambda_2|$. Figure~\ref{fig:app-range-theta}(c) shows
the inverse gap $1/\Delta$, measured in rounds, along the three
cuts. In each case, $1/\Delta$ scales approximately as $\theta^{-2}$,
as expected from the leading transition probabilities in Eq.~\eqref{eq:transition_prob}.
Thus reducing $\theta$ continues to slow relaxation even after the
stationary-state error has reached the detailed-balance plateau.
The broader intervals also give longer relaxation times at fixed
$\theta$, consistent with the increase in $h$ along this scan.

\subsection{Choice of transition interval for larger systems}
\label{app:flyby_system_size}

To determine how the required interval changes with system size,
we compute the fraction of the transition weight contained below
a given frequency. For each pair of eigenstates of $H_S$ with
$E_b>E_a$, let $\omega_{ba}=E_b-E_a$ and
$z_{j,ab}=\langle\phi_a|Z_{S,j}|\phi_b\rangle$.
For the perpendicular geometry, we use the site-resolved weight
$w_{ab}^{\perp}=\sum_j|z_{j,ab}|^2$, which sums the single-site
transition strengths of Eq.~\eqref{eq:transition_prob}. For the parallel geometry, we
use the equal-phase weight
$w_{ab}^{\parallel}=|\sum_j z_{j,ab}|^2$, which adds the site
amplitudes coherently.

These weights characterize the system
matrix elements for the two geometries. The full probabilities
for a specified multi-site trajectory include the frequency
filter and the site-dependent phases given in Sec.~\ref{subsec:multisite-flyby},
Eqs.~\eqref{eq:multisite-W-down} and~\eqref{eq:multisite-W-up}.

For either choice of transition weights $w_{ab}$, let $F(W)$ denote
the fraction of the total positive-frequency weight contained in
$[0,W]$. With $\omega_{ba}=E_b-E_a$, we have
\[
  F(W)
  = \Bigl(\sum_{0<\omega_{ba}\le W} w_{ab}\Bigr)
    \Big/ \Bigl(\sum_{\omega_{ba}>0} w_{ab}\Bigr),
  \qquad W\ge 0 ,
\]
where both sums run over eigenstate pairs $(a,b)$. For $0<p\le 1$,
we define the cutoff frequency as
\[
  \omega_p=\min\{W\ge 0 \mid F(W)\ge p\}.
\]
Thus $\omega_{0.99}$ is the smallest cutoff that captures at least
$99\%$ of the positive-frequency transition weight. Since the weights
depend only on the system Hamiltonian and the coupling operators,
the same cutoff applies at every target temperature.

\begin{figure}[H]
\centering
\includegraphics[width=0.95\columnwidth]{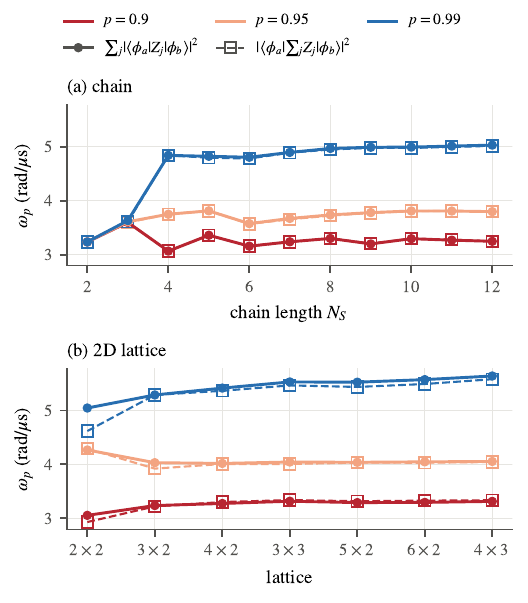}
\caption{
    \textit{Frequency distribution of transition weights.}
    Upper frequency $\omega_p$ containing a fraction $p$
    of the positive-frequency transition weight for
    (a)~open chains and (b)~rectangular lattices at
    $J=g=1\,\mathrm{rad}/\mu\mathrm{s}$.
    Colors indicate $p=0.90,0.95,0.99$.
    Filled symbols show the site-resolved perpendicular
    weight $w_{ab}^{\perp}$, and open symbols show the
    equal-phase parallel weight $w_{ab}^{\parallel}$.
}
\label{fig:app-wmax}
\end{figure}

Figure~\ref{fig:app-wmax} shows that the cutoffs vary little
with size beyond the smallest systems studied. For both
weightings, $\omega_{0.99}$ remains below
$6\,\mathrm{rad}/\mu\mathrm{s}$ for every chain and rectangular
lattice shown. This supports the common choice
$\Omega_{\mathrm{rel}}=[0,6]\,\mathrm{rad}/\mu\mathrm{s}$
in Sec.~\ref{sec:numerics}.

\section{Competition between flyby relaxation and noise}
\label{app:flyby-noise}

As discussed in Sec.~\ref{subsec:disc-noise}, repeated flybys drive
the system toward the fixed point $\rho_\infty$ of the ideal
protocol. Decay and dephasing also act during each round and
generally displace the system from this state. The noisy steady
state is reached when the relaxation induced by the flybys
compensates for this displacement over one round. We examine how this balance depends on the integrated coupling
strength $\theta$ and the target inverse temperature $\beta$,
and how it changes when several bath qubits interact with the
system in the same round. 

\subsection{Dependence on coupling strength and target temperature}
\label{app:noise-theta-beta}

\begin{figure}[H]
    \centering
    \includegraphics[width=0.90\columnwidth]
        {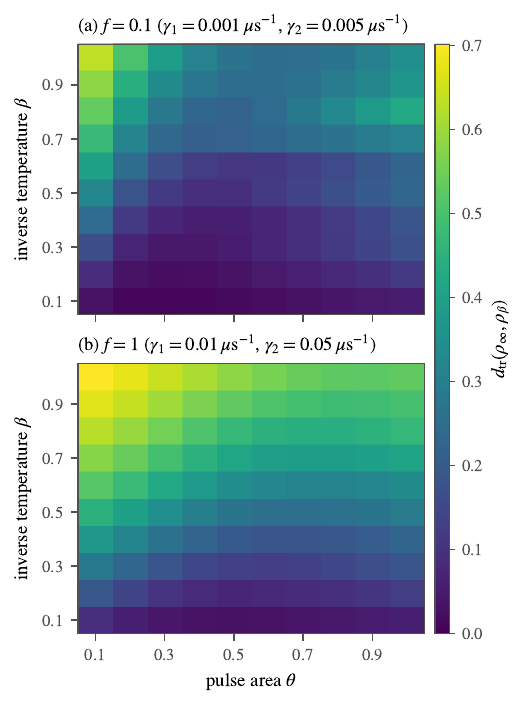}
   \caption{
    \textit{Effect of decay and dephasing on state preparation.}
    Trace distance between the noisy fixed point and the
    target Gibbs state $\rho_\beta$ as a function of the integrated
    coupling strength $\theta$ and inverse temperature $\beta$.
    The decay and dephasing rates of
    Eq.~\eqref{eq:exp-jump-operators} are scaled by
    (a)~$f=0.1$ and (b)~$f=1$ relative to the values in
    Table~\ref{tab:exp-errors}.
    Both panels use the same color scale.
}
    \label{fig:noise-theta-beta}
\end{figure}

We compute the trace distance following the procedure described in
Appendix~\ref{app:flyby_parameters}, including Rydberg decay and
dephasing in the one-round quantum channel while neglecting disorder
in the atomic positions. Both noise rates are scaled by a common
factor $f$. Figure~\ref{fig:noise-theta-beta} shows the trace distance
between the noisy fixed point and the target Gibbs state $\rho_\beta$
as a function of $\theta$ and $\beta$ for two values of $f$.

At small $\theta$, noise dominates the steady-state error. The flyby
transition probabilities scale as $\theta^2$
[Eq.~\eqref{eq:transition_prob}], so relaxation is slow
[Fig.~\ref{fig:app-range-theta}] and each flyby corrects only a small
part of the disturbance produced in one round. Increasing $\theta$
strengthens relaxation and initially reduces the error. At large
$\theta$, however, higher-order corrections to the transition
probabilities increase the intrinsic error of the flyby. The
competition between these effects favors intermediate coupling.

At fixed $\theta$, the trace distance generally increases with
$\beta$, particularly at weak coupling. For small $\beta$, the
target Gibbs state is already close to the infinite-temperature
state, so noise-induced heating has little effect. For larger
$\beta$, the target state is colder and heating produces a larger
deviation from $\rho_\beta$.

Reducing the noise scale factor from $f=1$ to $f=0.1$ enlarges the
region in the $(\theta,\beta)$ plane over which the trace distance
remains small.

\subsection{Relaxation with several bath qubits per round}
\label{app:noise-several-baths}

\begin{figure}[H]
    \centering
    \includegraphics[width=\columnwidth]
        {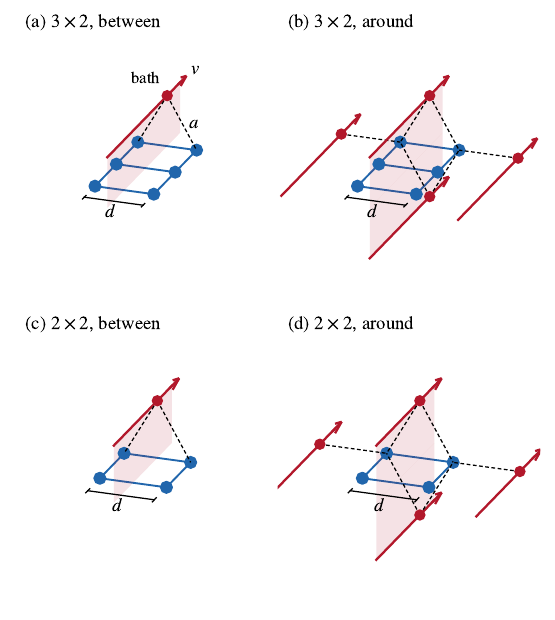}
    \caption{
    \textit{Single- and multi-bath flyby geometries.}
    Bath trajectories for the $3\times2$ lattice (a,b)
    and the $2\times2$ lattice (c,d).
    In (a,c), a single bath qubit passes between the columns.
    In (b,d), four bath qubits pass around the lattice
    in the same round.
    Blue and red dots represent system and bath qubits,
    respectively, and red arrows indicate the direction
    of bath motion.
    }
    \label{fig:noise-bath-paths}
\end{figure}

Another way to strengthen relaxation is to drive transitions at
several sites in the same round. We compare two bath geometries on
the $3\times2$ and $2\times2$ lattices
[Fig.~\ref{fig:noise-bath-paths}]. In the first geometry, a single
bath qubit passes between the lattice columns. In the second, four
bath qubits pass along the perimeter of the lattice in the same
round. Using the quantum trajectory method, we evaluate the relative
energy error $|\langle H_S\rangle_k-E_\beta|/|E_\beta|$ as a
function of the round number $k$, including the same sources
of noise as in Sec.~\ref{subsec:exp-results}.

\begin{figure}[H]
    \centering
    \includegraphics[width=\columnwidth]
        {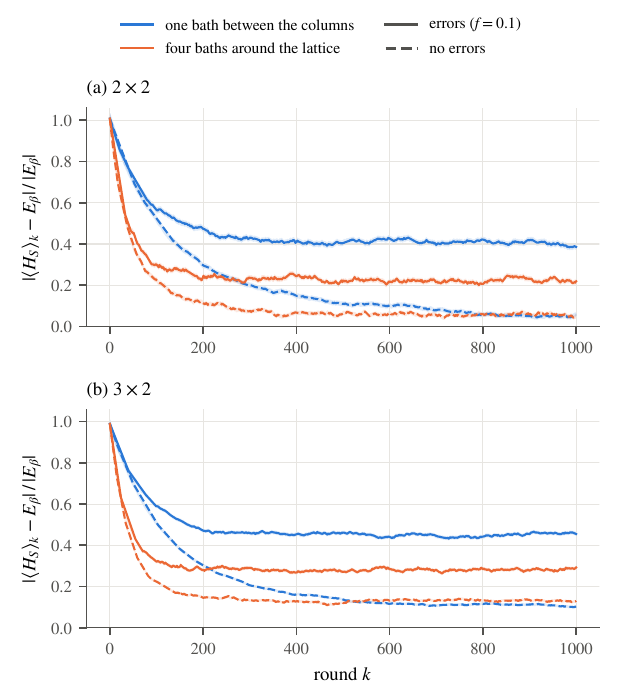}
    \caption{
    \textit{Effect of the number of bath qubits on convergence.}
    Relative energy error
    $|\langle H_S\rangle_k-E_\beta|/|E_\beta|$ as a function
    of the round number $k$ for (a)~the $2\times2$ lattice
    and (b)~the $3\times2$ lattice.
    Blue and orange curves correspond to the one- and
    four-bath geometries in Fig.~\ref{fig:noise-bath-paths},
    respectively.
    Solid curves show the results with noise at $f=0.1$,
    and dashed curves show the corresponding noiseless dynamics.
}
    \label{fig:noise-bath-energy}
\end{figure}

\newpage
With noise present, the four-bath geometry reaches its energy
plateau in fewer rounds and has a smaller long-time relative energy
error on both lattices [Fig.~\ref{fig:noise-bath-energy}]. At
$f=0.1$, the plateau decreases from approximately $0.45$ to $0.28$
on the six-qubit lattice and from $0.40$ to $0.22$ on the four-qubit
lattice. The improvement is large enough to persist across system
sizes: the six-qubit system with four bath qubits reaches its
plateau in fewer rounds and with a smaller relative energy error
than the four-qubit system with a single bath qubit.

The noiseless curves show the same trend in convergence speed:
the energy reaches its plateau in fewer rounds with four bath qubits
than with one. For both geometries, the final relative energy error
is smaller in the absence of noise.

\end{document}